\documentclass[a4paper,11pt]{article}
\pdfoutput=1
\usepackage{jheppub}
\usepackage{amsthm}
\usepackage{mathtools}
\usepackage{booktabs}
\usepackage{array}

\theoremstyle{plain}
\newtheorem*{hypothesisH}{Hypothesis H}

\newcommand{\E}{\mathbb{E}}
\newcommand{\one}{\mathbf{1}}
\DeclareMathOperator{\tr}{tr}
\DeclareMathOperator{\Var}{Var}
\DeclareMathOperator{\Wg}{Wg}

\newcommand{\dd}{\mathrm{d}}
\newcommand{\UV}{\mathrm{UV}}

\newcommand{\rUV}{r_{\mathrm{UV}}}
\newcommand{\RUV}{R_{\mathrm{UV}}}
\newcommand{\rIR}{r_{\mathrm{IR}}}
\newcommand{\RIR}{R_{\mathrm{IR}}}
\newcommand{\Rt}{\tilde R}
\newcommand{\RtUV}{\tilde R_{\mathrm{UV}}}
\newcommand{\RtIR}{\tilde R_{\mathrm{IR}}}
\newcommand{\rhoUV}{\rho_{\mathrm{UV}}}
\newcommand{\rhoIR}{\rho_{\mathrm{IR}}}
\newcommand{\muUV}{\mu_{\mathrm{UV}}}
\newcommand{\muIR}{\mu_{\mathrm{IR}}}
\newcommand{\DU}{D_U}
\newcommand{\MAX}{\mathrm{MAX}}
\newcommand{\Hil}{\mathcal{H}}
\newcommand{\Sym}{\mathcal{S}}
\newcommand{\Ric}{\mathcal{R}}
\newcommand{\GN}[1]{G_N(#1)}
\newcommand{\ket}[1]{\lvert #1\rangle}
\newcommand{\bra}[1]{\langle #1\rvert}

\numberwithin{equation}{section}

\title{Scale invariance of the generalized entropy in a non-isometric code}

\author{Jong-Hyun Baek}
\affiliation{Korea Research Network for Theoretical Physics, Seoul 02707, Korea}
\emailAdd{jonghbaek@gmail.com}

\abstract{Susskind and Uglum argued that the ultraviolet divergence of horizon entanglement is
absorbed into Newton's constant, leaving the generalized entropy independent of the cutoff. We
realize this transfer in the non-isometric black hole code of Akers et al., by absorbing a factorized
shell of near-horizon Hawking pairs into the code and straightening their lines through the
postselection. With a single Haar-random unitary, the entanglement spectrum of the shell moves from the
bulk entropy to the area term in every replica contraction, exactly and at finite dimension. For a
thermal shell, the new code contains a non-unitary filter that can make the norm of encoded states
fluctuate. With an independent unitary for each emission, the transfer holds for each candidate island.
Given field-theory input and assumptions on the edge of the shell, the area term in the single-unitary
model runs like the inverse Newton constant at one loop, in the terms logarithmic in the cutoff.}


\begin{document}
\maketitle
\flushbottom

\section{Introduction}
\label{sec:intro}

Quantum error correction gives a precise language for the emergence of semiclassical
spacetime~\cite{Almheiri:2014lwa,Pastawski:2015qua,Dong:2016eik,Harlow:2016vwg,Hayden:2016cfa}, but the
interior of an old black hole cannot be encoded isometrically: after the Page
time~\cite{Page:1993df,Page:1993wv}, the Hilbert space of the effective description of the
interior can be much larger than that of the fundamental black hole $B$, of dimension $|B|=e^{S_{\mathrm{BH}}}$, where
$S_{\mathrm{BH}}$ is the Bekenstein--Hawking entropy. Akers, Engelhardt, Harlow, Penington and
Vardhan (AEHPV) proposed that the map from the effective to the fundamental description is a
\emph{non-isometric} code~\cite{Akers:2022qdl}: a random unitary followed by a postselection, in
the spirit of the final-state proposal~\cite{Horowitz:2003he,Gottesman:2003up,Lloyd:2013bza}.
The map has a large kernel, yet it approximately preserves the inner products of states of
sub-exponential complexity, and it reproduces the quantum extremal surface prescription and the
Page
curve~\cite{Penington:2019npb,Almheiri:2019psf,Almheiri:2019hni,Penington:2019kki,Almheiri:2019qdq,Almheiri:2020cfm}.
In its dynamical version~\cite{Akers:2022qdl}, the fundamental unitary emits
radiation, and the holographic map postselects each interior partner of a Hawking quantum
together with a quantum emitted by the unitary onto a maximally entangled state. The lines of
such diagrams can be straightened, which makes the unitarity of
the black-hole $S$-matrix manifest up to small corrections~\cite{Kim:2022pfp}; see
also~\cite{DeWolfe:2023iuq,DeWolfe:2023wcb}.

The effective description comes with a cutoff, and in the continuum the entanglement across the
horizon is ultraviolet divergent~\cite{Bombelli:1986rw,Srednicki:1993im,tHooft:1984kcu}.
Susskind and Uglum argued that the divergence is absorbed into the renormalization of Newton's
constant, so that the generalized entropy $A/4G_N+S_{\mathrm{matter}}$, with $A$ the horizon
area, $G_N$ Newton's constant and $S_{\mathrm{matter}}$ the entropy of the matter fields outside
the horizon, does not depend on the
cutoff~\cite{Susskind:1994sm,Callan:1994py,Kabat:1995eq,Jacobson:1994iw}; lowering the cutoff
moves the entanglement of the removed modes from $S_{\mathrm{matter}}$ to $A/4G_N$. The relation
has been checked at one loop for free
fields~\cite{Fursaev:1994ea,Demers:1995dq,Larsen:1995ax,Solodukhin:2011gn} and formulated as a
Wilsonian flow~\cite{Jacobson:2012ek}. The same combination enters the island
formula~\cite{Penington:2019npb,Almheiri:2019psf,Almheiri:2019hni,Almheiri:2020cfm}, which in
the AEHPV code reads~\cite{Akers:2022qdl}
\begin{equation}
  S(R)\simeq\min\bigl\{S(\psi_R),\ \log|B|+S(\psi_{\ell rR})\bigr\},
  \label{eq:island-code}
\end{equation}
where $S(R)$ is the von Neumann entropy of the normalized state of the radiation in the
fundamental description, $\psi$ is the effective state, possibly mixed, of the infalling modes $\ell$, the interior partners $r$ of the
emitted quanta and the radiation $R$, $\psi_X$ is its reduced state on $X$, $\log|B|$ stands
in the place of the area term, and $\simeq$ denotes equality at leading order in the large
dimensions.

For isometric codes, the Susskind--Uglum relation has a precise form: a renormal\-ization-group
flow of the code subspace shifts the area operator by the entropy of the integrated-out modes
and preserves the generalized entropy~\cite{Gesteau:2023hbq,Dong:2025rg}. The AEHPV codes
are not isometric, so the norm of an encoded state can fluctuate from one realization of the code to another.
\emph{We construct the renormalization-group flow of the non-isometric code and ask how a change of cutoff
redistributes the two terms of the generalized entropy.}

\begin{figure}[t]
  \centering
  \includegraphics[width=\textwidth]{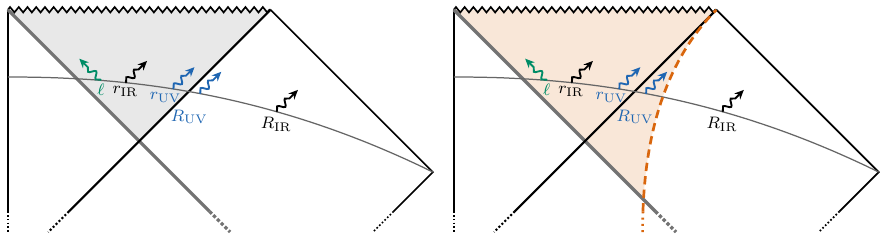}
  \caption{Coarse-graining on the Penrose diagram of a black hole formed by collapse,
  before (left) and after (right). The solid
  diagonal is the event horizon, the thick gray line the infalling matter that forms the black hole,
  and the thin curve a time slice. The wavy arrows pointing right are outgoing Hawking modes, ultraviolet (UV) or infrared (IR): the
  exterior modes $\RUV$ and $\RIR$ are entangled with their interior partners $\rUV$ and $\rIR$. The
  pairs $\rUV\RUV$ form the shell to be integrated out, closest to the horizon and emitted last, and
  $\rIR\RIR$ are the IR pairs. The arrow pointing left is an infalling interior mode $\ell$,
  which is not a partner of the outgoing modes and is not affected by integrating out the shell. Left:
  at the original cutoff, both pairs straddle the event horizon, which bounds the black hole (shaded).
  Right: the shell, including $\RUV$, is counted with the black hole. The dressed black hole (shaded)
  is bounded by a stretched horizon (dashed), a timelike curve just outside the event
  horizon~\cite{Susskind:1993if}; on the time slice, $\RUV$ lies between the two. The spacetime
  and the slice are the same in both panels, and $\log|B|$ is unchanged. The area term grows from $\log|B|$ to $\log|B|$ plus the
  entanglement entropy between $\rUV$ and $\RUV$, and the bulk entropy falls by the same amount.}
  \label{fig:penrose}
\end{figure}

For an exterior observer, the division between the black hole and its thermal atmosphere depends on the
cutoff~\cite{Harlow:2014yka}. A thermal mode at proper distance $y$ from the horizon has local energy of order
$1/y$. Lowering the cutoff on this energy to $k$ therefore moves the stretched horizon~\cite{Susskind:1993if} out to
$y\sim1/k$, and the modes inside it count as part of the black hole. We implement this in the code by coarse-graining: we
integrate out a shell of near-horizon Hawking pairs, in the Wilsonian spirit~\cite{Wilson:1973jj}
(figure~\ref{fig:penrose}). The pairs cannot simply be traced out of the effective state, because the encoding map acts on
their interior partners. Instead, we absorb the shell, in its fixed state, into the map and count its exterior partners with
the black hole. We call the result the \emph{dressed black hole} and its boundary the \emph{dressed horizon}. We assume that
the shell factorizes from all other modes, the \emph{infrared (IR) modes}. These are the infalling modes $\ell$ and the
remaining Hawking pairs, the \emph{IR pairs}.

In the circuit diagram, the postselection joins each interior partner of the shell to a quantum emitted by the
unitary, so the line of each pair can be straightened~\cite{Kim:2022pfp}. The exterior partners then become outputs of
the unitary, up to an operator set by the state of the shell, the \emph{filter}. The fundamental state does not change, so
neither do the entropies of the radiation outside the shell. What changes is how they split into an area term and a bulk
entropy: the entanglement of the shell moves from the bulk entropy to the area term. The area term grows by the entropy of the
shell, not by the logarithm of its dimension. The generalized entropy is thus \emph{scale invariant}: it does not depend on
the cutoff.

Our main results are the following. First, in the global Haar model, with a single Haar-random unitary, this transfer is exact
at finite dimension. It holds in every term of the replica calculation and for any state of the IR modes. Second, in the dynamical
model, with an independent unitary for each emission, the black holes of earlier emissions compete with the dressed black hole.
At leading order, the area term of the code is then the smallest of their areas. Third,
the filter can make the norm of encoded states fluctuate, even when the IR pairs are maximally entangled. Fourth, we take the
entropy of the shell and the running of Newton's constant from field theory, where their terms logarithmic in the cutoff are
known to agree. In these terms, the area of the dressed horizon runs like $1/G_N$, for a shell of outgoing and
ingoing pairs whose outer edge adds no logarithm. In the global Haar model, this area is the area term of the code. In the
dynamical model with the Hawking flux, it is not, because the black hole just before the shell was emitted has a smaller area.

\paragraph{Related work.} Several works study how a code or its entropy changes with the cutoff. Gesteau~\cite{Gesteau:2023hbq}
derived a Ryu--Takayanagi formula at each cutoff for the asymptotically isometric codes of large-$N$
holography~\cite{Faulkner:2022ada}, leaving open the larger codes needed for evaporating black holes. Dong, Marolf and Rath~\cite{Dong:2025rg} constructed infrared codes from
ultraviolet codes with complementary recovery. Akers, Moosa and Reinking~\cite{Akers:2026cont} refined the cutoff of algebras
with a central area operator, keeping the generalized entropy fixed, and obtained a type II$_\infty$ crossed
product~\cite{Witten:2021unn,Chandrasekaran:2022cip,Chandrasekaran:2022eqq} in the limit. There the shift of the area is
built into the embedding maps; here it follows from the encoding map. See also~\cite{Dong:2023kyr,Furuya:2020tzv}.

A related question is whether the modes that are integrated out have a flat entanglement spectrum. The construction
of~\cite{Dong:2025rg} divides their spectrum into narrow windows, to keep it approximately flat. Dong and
Marolf~\cite{Dong:2019piw} argued that the flat spectrum of holographic codes persists at one loop, so other effects in the
flow must compensate the thermal spectrum of these modes. Here nothing compensates it: we keep the full spectrum, and the
filter carries its deviation from flatness. The shell enters the replica sums like a link that is not maximally entangled in a
random tensor network~\cite{Cheng:2022ori}.

The remaining works are on evaporating black holes. Akers et al.~\cite{Akers:2022qdl} also straightened some of the Hawking lines
and counted them with the black hole, to estimate the complexity of distinguishing interior states. Here the straightened pairs
form a shell at the cutoff and need not be maximally entangled. Hollowood et al.~\cite{Hollowood:2021grey} showed that several
islands can compete because evaporation is irreversible: the radiation gains more entropy than the black hole loses.
Section~\ref{sec:newton} uses the same comparison. Gyongyosi et al.~\cite{Gyongyosi:2023map} built a holographic map from a
sequence of random unitaries and derived the minimization over islands. Here we coarse-grain a map of this kind. Tu et
al.~\cite{Tu:2026page} split the change of the generalized entropy in one evaporation step into an area term and a relative
entropy. We find a similar split in section~\ref{sec:invariance}, for the shift of the area when the cutoff changes.

\paragraph{Outline.} Section~\ref{sec:model} sets up the global Haar model and its exact replica
contractions. Section~\ref{sec:coarse} integrates out a shell, first in the global Haar model and
then in the dynamical model; section~\ref{sec:norm} studies the norm fluctuations,
section~\ref{sec:shells} the near-horizon shells and the matching to gravity, and
section~\ref{sec:discussion} summarizes the results and discusses the assumptions and the open questions. Appendix~\ref{app:moments}
derives the replica moments of the global Haar model, appendix~\ref{app:derivations} collects the
derivations for sections~\ref{sec:coarse} and~\ref{sec:norm}, and appendix~\ref{app:static}
compares with the static AEHPV code, in which the interior partners enter the unitary.

\section{The global Haar model}
\label{sec:model}

Section~\ref{sec:code} defines the code and shows that it is exactly isometric on states whose
pairs are in a fixed maximally entangled state;
section~\ref{sec:replica} derives its replica moments and effective areas. Derivations are
collected in appendix~\ref{app:moments}.

\subsection{The code}
\label{sec:code}\label{sec:themodel}

\paragraph{The model.} The effective description consists of the infalling (left-moving) interior modes $\ell$, the
interior partners $r$ of the outgoing Hawking quanta, the radiation $R$, and a reference $L$
that purifies the effective state of $\ell rR$; for the product states of~\cite{Akers:2022qdl}, it
purifies only the infalling matter and is trivial when that is pure. For each system $X$, we write
$\Hil_X$ for its Hilbert space, $|X|\equiv\dim\Hil_X$, and $\one_X$ for the identity on $\Hil_X$,
which we often leave implicit on spectator systems. The fundamental description
consists of the black hole $B$ and the radiation. The fundamental dynamics is a unitary
\begin{equation}
  U:\ \Hil_\ell\otimes\Hil_f\to\Hil_B\otimes\Hil_{\Rt},\qquad
  \DU\equiv|\ell||f|=|B||\Rt|,
  \label{eq:U}
\end{equation}
which acts on the infalling modes and an ancilla $f$
prepared in a fixed state $\ket0_f$. Let $\Rt$ denote the radiation output of $U$, with
$|\Rt|=|r|$. The encoding contracts $\Rt$ with the interior partners $r$ through
$\bra{\MAX}_{\Rt r}$. Here $\ket{\MAX}_{\Rt r}\equiv|r|^{-1/2}\sum_j\ket{j}_{\Rt}\ket{j}_r$, with
$\{\ket j\}$ an orthonormal basis of $\Hil_r$ carried to $\Hil_{\Rt}$. The postselected subsystem
is $P\equiv\Rt r$, of dimension $|P|=|r|^2$, and the code is
\begin{equation}
  V=\sqrt{|P|}\,\bigl(\bra{\MAX}_{\Rt r}\otimes\one_B\bigr)\bigl(U\otimes\one_r\bigr)
  \bigl(\one_\ell\otimes\ket{0}_f\otimes\one_r\bigr):\ \Hil_\ell\otimes\Hil_r\to\Hil_B .
  \label{eq:V}
\end{equation}
\begin{figure}[t]
  \centering
  \includegraphics[width=0.38\textwidth]{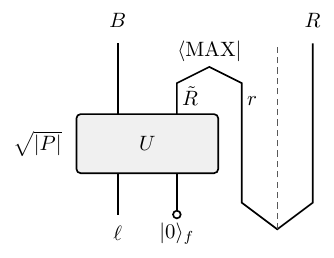}
  \caption{The code~\eqref{eq:V} in the global Haar model. Entangled pairs are drawn as two vertical legs joined
  at an angle: the angle at the bottom is a Hawking pair of the
  effective state, with interior partner $r$ and radiation $R$, and the inverted angle at the top
  is the postselection of $r$ together with the radiation output $\Rt$ of $U$ on $\bra{\MAX}$, and
  $\sqrt{|P|}=|r|$ is the normalization. The dashed line through the vertex of the Hawking pair
  separates the black hole $B$ from the radiation $R$.}
  \label{fig:model}
\end{figure}
The fundamental state associated with an effective state
$\ket{\psi}\in\Hil_L\otimes\Hil_\ell\otimes\Hil_r\otimes\Hil_R$ is
\begin{equation}
  \ket{\Psi}=(V\otimes\one_{LR})\ket{\psi}.
  \label{eq:Psi}
\end{equation}
The dynamical code of~\cite{Akers:2022qdl} has the form~\eqref{eq:V}: its postselection consists
only of the projections of the radiation output $\Rt$ and the interior partners on $\bra{\MAX}$;
their static code, compared in appendix~\ref{app:static}, uses a different map. In the
\emph{global Haar model}, we take $U$ to be a single Haar-random unitary on $U(\DU)$
(figure~\ref{fig:model}). In the \emph{dynamical model}, a version of the block random unitary model
of~\cite{Akers:2022qdl} with step-dependent dimensions, $U$ is instead a circuit of independent Haar-random unitaries, one for each
emission; section~\ref{sec:dynmodel} defines it and compares the two.

\paragraph{The normalization.} In components,
$V\ket{a,s}=\sqrt{|r|}\sum_b U_{(b,s),(a,0)}\ket{b}$, where $\ket{a,s}\equiv\ket a_\ell\ket s_r$
for basis states $a$ of $\ell$ and $s$ of $r$, $b$ runs over a basis of $B$, the row index of $U$
runs over $B$ and $\Rt$, and the column index over $\ell$ and $f$. Let $\E$ denote the average over
the code and $\bar U_{ij}$ the complex conjugate of the matrix element $U_{ij}$. In the global
Haar model, $\E[U_{ij}\bar U_{i'j'}]=\delta_{ii'}\delta_{jj'}/\DU$, so
\begin{equation}
  \E\,V^\dagger V=|r|\,\frac{|B|}{\DU}\,\one_{\ell r}=\one_{\ell r}.
  \label{eq:first-moment}
\end{equation}
For a fixed effective state, independent of $U$, the norm $\langle\Psi|\Psi\rangle$ is therefore
one on average, but it can fluctuate between realizations. The postselection
belongs to the holographic map rather than to a physical
process~\cite{Akers:2022qdl,Kim:2022pfp}. The map~\eqref{eq:V} is an
isometry for every $U$ if and only if $|r|=1$, and it has a kernel for generic $U$ if and only if
$|\ell||r|>|B|$, that is $|r|^2>|f|$.

\begin{figure}[t]
  \centering
  \includegraphics[width=0.734\textwidth]{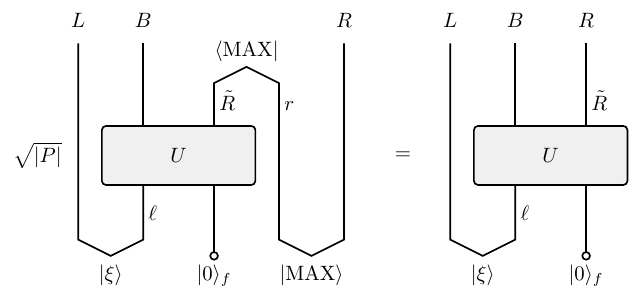}
  \caption{Straightening of a maximally entangled pair~\eqref{eq:hawking}. Left: a pair $rR$ in the
  state $\ket{\MAX}$, with the infalling modes $\ell$ entangled with the reference $L$ in the state
  $\ket\xi$. Right: the isometry $\tilde V$, whose radiation output $\Rt$ is carried to
  $R$. The two sides are equal for every $U$.}
  \label{fig:snake}
\end{figure}

\paragraph{Maximally entangled pairs.} Let
\begin{equation}
  \tilde V\equiv U\,\bigl(\one_\ell\otimes\ket0_f\bigr):\ \Hil_\ell\to\Hil_B\otimes\Hil_{\Rt},
  \label{eq:Vtilde}
\end{equation}
an isometry from $\ell$ to $B\Rt$, so that
$V=|r|\,(\one_B\otimes\bra{\MAX}_{\Rt r})(\tilde V\otimes\one_r)$. For a maximally entangled pair
$\ket{\MAX}_{rR}$, with $|R|=|r|$, the contraction identifies the radiation output $\Rt$ with the
exterior radiation $R$: for every $U$ and every state $\ket\xi_{L\ell}$,
\begin{equation}
  (V\otimes\one_{LR})\bigl(\ket\xi\otimes\ket{\MAX}_{rR}\bigr)
  =\bigl(\one_B\otimes I_{\Rt\to R}\otimes\one_L\bigr)(\tilde V\otimes\one_L)\ket\xi,\qquad
  I_{\Rt\to R}\equiv\sum_j\ket{j}_R\bra{j}_{\Rt}.
  \label{eq:hawking}
\end{equation}
Diagrammatically, the line from the radiation output $\Rt$, through the postselection, down the
interior partner and up its exterior partner is straightened into a single line
(figure~\ref{fig:snake}). The
encoding is therefore exactly isometric, for each realization of $U$, on the subspace of states
whose pairs are in the fixed state $\ket{\MAX}_{rR}$, even when it has a kernel. Section~\ref{sec:coarse-def} shows that pairs in other states
straighten into a filter on the radiation.

In the global Haar model, for maximally entangled pairs and a pure infalling state $\ket\xi_\ell$,
the encoded state is therefore $U(\ket\xi_\ell\otimes\ket0_f)$, a Haar-random state on $B\otimes R$ as in Page's
calculation~\cite{Page:1993df}.

\subsection{Replica moments and the island formula}
\label{sec:replica}\label{sec:weights}\label{sec:entropy}

\paragraph{Moment operators.} We take the replica index to be an integer $n$ with
$1\le n\le\min(|\ell|,|r|)$; for larger $n$, the permutation operators on $\ell$ or $r$ defined
below are not linearly independent, and the code weights below would not be unique. The averages of all the quantities below are controlled by the
moment operators
\begin{equation}
  M_n\equiv\E\bigl[(V^\dagger V)^{\otimes n}\bigr],\qquad\text{acting on }(\Hil_\ell\otimes\Hil_r)^{\otimes n}.
  \label{eq:Mn}
\end{equation}
Let $\Sym_n$ be the symmetric group on $n$ letters. For $\sigma,\pi\in\Sym_n$ and any Hilbert space
$\Hil$, the operator $T_\sigma$ on $\Hil^{\otimes n}$ permutes the tensor factors,
\begin{equation}
  T_\sigma\bigl(\ket{i_1}\otimes\cdots\otimes\ket{i_n}\bigr)
  =\ket{i_{\sigma^{-1}(1)}}\otimes\cdots\otimes\ket{i_{\sigma^{-1}(n)}},
  \label{eq:Tsigma}
\end{equation}
so that $T_\sigma T_\pi=T_{\sigma\pi}$; a superscript, $T^{(X)}_\sigma$, indicates the system on
whose $n$ copies it acts. We write $e$ for the identity permutation, $\tau\equiv(12\cdots n)$ for
the cyclic permutation and $(12)$ for the transposition of the first two letters. The number of
disjoint cycles of $\sigma$, fixed points included, is $C(\sigma)$. With $n_i$ the length of the
$i$-th cycle, $|\sigma|\equiv n-C(\sigma)=\sum_i(n_i-1)$ is the minimal number of transpositions
whose product is $\sigma$.

In the global Haar model, the average over $n$ copies of $U$ and $U^\dagger$ is a sum over replica
contractions: a permutation $\alpha$ pairs the output indices of the copies of $U$ with those of
$U^\dagger$, and $\beta$ pairs their input indices. The output pairing closes the black-hole indices
into $C(\alpha)$ loops, each giving a factor $|B|$, and the postselection carries the same $\alpha$
to the interior partners $r$, while $\beta$ acts on the infalling modes $\ell$. With a factor $|r|$
per copy from the normalization of the postselection, and the unitary Weingarten function
$\Wg$~\cite{Collins:2002qc,Collins:2004jm} from the Haar average, the moment is
\begin{equation}
  M_n=\sum_{\alpha,\beta\in\Sym_n}W_{\alpha\beta}\,T^{(\ell)}_\beta\otimes T^{(r)}_\alpha,\qquad
  W_{\alpha\beta}=|r|^n\,|B|^{C(\alpha)}\,\Wg\bigl(\alpha\beta^{-1},\DU\bigr).
  \label{eq:Wab}
\end{equation}
We call $W_{\alpha\beta}$ the code weight of the contraction $(\alpha,\beta)$. At fixed $n$ and large
$\DU$, the leading contractions have $\alpha=\beta$: at fixed $\alpha$, $W_{\alpha\beta}/W_{\alpha\alpha}$
is of order $\DU^{-|\alpha\beta^{-1}|}$.

Equation~\eqref{eq:Wab} is derived in appendix~\ref{app:haar-code}. The identity permutation $e$
has $n$ black-hole loops and the cyclic permutation $\tau$ a single one, and the diagonal weights
$W_{ee}$ and $W_{\tau\tau}$ both carry $\Wg(e,\DU)$, so $W_{\tau\tau}/W_{ee}=|B|^{1-n}$ at any
$\DU$. This ratio is the origin of the $\log|B|$ area term.

At $n=2$, with $\Wg(e,\DU)=1/(\DU^2-1)$ and
$\Wg((12),\DU)=-1/(\DU(\DU^2-1))$~\cite{Collins:2002qc,Collins:2004jm}, the code weights are
\begin{equation}
  \begin{aligned}
  W_{ee}&=\frac{\DU^2}{\DU^2-1},&\qquad W_{(12)(12)}&=\frac{\DU^2}{|B|(\DU^2-1)},\\
  W_{e(12)}&=-\frac{\DU}{\DU^2-1},&\qquad W_{(12)e}&=-\frac{\DU}{|B|(\DU^2-1)}.
  \end{aligned}
  \label{eq:W2}
\end{equation}

\paragraph{Radiation moments.} Let $X$ be a subsystem of $LR$, the systems on which the code does not act, $\bar X$ its
complement in $LR$, and $\psi$ an effective state independent of $U$. The fundamental state of $X$,
\begin{equation}
  \rho_X\equiv\tr_{B\bar X}\ket{\Psi}\!\bra{\Psi},
  \label{eq:rhoX}
\end{equation}
is not normalized: its trace is $N_\psi\equiv\langle\Psi|\Psi\rangle
=\bra{\psi}V^\dagger V\otimes\one_{LR}\ket{\psi}$, the squared norm of $\ket\Psi$, which we call its
norm and which can fluctuate with $U$. The physical state, conditioned on the postselection, is
$\hat\rho_X\equiv\rho_X/N_\psi$ for $N_\psi>0$. The replica calculation
computes the moments $\E\tr\rho_X^n$ of the unnormalized state; we relate them to the entropies of
$\hat\rho_X$ at the end of this section. Writing $\tr\rho_X^n$ as a trace over $n$ copies and
averaging over $U$, as in appendix~\ref{app:replica-formula}, gives the replica formula
\begin{equation}
  \E\tr\rho_X^n=\sum_{\alpha,\beta\in\Sym_n}W_{\alpha\beta}\,Z_{\alpha\beta}[\psi;X],\qquad
  Z_{\alpha\beta}[\psi;X]\equiv\tr\Bigl[\bigl(T^{(\ell)}_\beta\otimes T^{(r)}_\alpha\otimes T^{(X)}_\tau\otimes\one_{\bar X}^{\otimes n}\bigr)
  \bigl(\ket{\psi}\!\bra{\psi}\bigr)^{\otimes n}\Bigr].
  \label{eq:replica-formula}
\end{equation}
Each code weight multiplies the effective-state contraction $Z_{\alpha\beta}[\psi;X]$, which joins
$n$ copies of the effective state along the permutations $\beta$, $\alpha$ and $\tau$. For pure infall, the
effective-state contraction does not depend on $\beta$. Appendix~\ref{app:pure} does the sum over $\beta$ in closed
form, and the replica sum becomes a single sum over $\alpha$ with positive weights proportional to
$|B|^{C(\alpha)-n}$. Here and below, $\psi_Y$ denotes the reduced effective state
on a subsystem $Y$, $S_n(\rho)\equiv\frac{1}{1-n}\log\tr\rho^n$ for $n\ne1$ the R\'enyi entropies,
$S=S_1$ their limit at $n=1$, and all logarithms are natural.

At $n=2$, the four contractions have a simple interpretation. The identity contraction joins the two
copies only on $X$, giving $\tr\psi_X^2$, and the swap of both pairings joins them also on $\ell$
and $r$, giving $\tr\psi_{\ell rX}^2$; the two mixed contractions join them on $X$ and on one of
$\ell$ and $r$. With~\eqref{eq:W2},
\begin{equation}
  \E\tr\rho_X^2=\frac{1}{\DU^2-1}\Bigl[\DU^2\Bigl(\tr\psi_X^2+\frac{\tr\psi_{\ell rX}^2}{|B|}\Bigr)
  -\DU\Bigl(\tr\psi_{\ell X}^2+\frac{\tr\psi_{rX}^2}{|B|}\Bigr)\Bigr].
  \label{eq:purity-n2}
\end{equation}
These are the only contractions at $n=2$, so~\eqref{eq:purity-n2} is exact. For pure infall,
$\tr\psi_{\ell X}^2=\tr\psi_X^2$ and $\tr\psi_{\ell rX}^2=\tr\psi_{rX}^2$, so
\begin{equation}
  \E\tr\rho_X^2=\frac{\DU}{\DU+1}\Bigl(\tr\psi_X^2+\frac{1}{|B|}\,\tr\psi_{rX}^2\Bigr).
  \label{eq:purity-n2-pure}
\end{equation}
For maximally entangled pairs with pure infall and $X=R$, $\psi_R=\one_R/|r|$, $\psi_{rR}$ is pure
and $N_\psi=1$, so~\eqref{eq:purity-n2-pure} gives the exact mean radiation purity $(|B|+|r|)/(|B||r|+1)$ of Lubkin and
Page~\cite{Lubkin:1978,Page:1993df}.

\paragraph{Generalized entropy and the island formula.} The diagonal contractions of the identity
$e$ and of the cyclic permutation $\tau$ are, with $Z_{\alpha\beta}\equiv Z_{\alpha\beta}[\psi;X]$,
\begin{equation}
  \begin{aligned}
  W_{ee}Z_{ee}&=W_{ee}\,e^{-(n-1)S_n(\psi_X)},\\
  W_{\tau\tau}Z_{\tau\tau}&=W_{ee}\,e^{-(n-1)[\,\log|B|+S_n(\psi_{\ell rX})\,]}.
  \end{aligned}
  \label{eq:two-terms}
\end{equation}
The cyclic contraction adds $\ell$ and $r$ to the bulk R\'enyi entropy together with a term $\log|B|$, and
the common factor $W_{ee}$ drops out of the comparison. This relative weight plays the role of
the area term in the island formula~\eqref{eq:island-code}, so we take it as the \emph{effective
area} at R\'enyi index $n$ and define the generalized R\'enyi entropy with it:
\begin{equation}
  \mathcal A_n\equiv\frac{1}{1-n}\log\frac{W_{\tau\tau}}{W_{ee}},\qquad
  S_{\mathrm{gen},n}(X)\equiv\mathcal A_n+S_n(\psi_{\ell rX})
  =\frac{1}{1-n}\log\frac{W_{\tau\tau}Z_{\tau\tau}}{W_{ee}}.
  \label{eq:An}
\end{equation}
The second form shows that both candidates of the island formula are diagonal terms of the replica
sum in units of $W_{ee}$: $S_{\mathrm{gen},n}(X)$ that of $\tau$, and $S_n(\psi_X)$ that of $e$.
In the global Haar model, $\mathcal A_n=\log|B|$ at every integer $n\ge2$ and every finite $\DU$;
at $n=1$, where $\tau=e$, we define $\mathcal A_1$ by continuation in $n$, so that
$\mathcal A_1=\log|B|$.

Passing to the von Neumann entropy of $\hat\rho_X$ takes three approximations, as
in~\cite{Akers:2022qdl}. First, the dimensions are large. Second,
the identity or the cyclic contraction dominates the replica sum. At $n=2$, this holds for $|f|\gg1$: by the
bound in appendix~\ref{app:offdiag}, the other two terms
of~\eqref{eq:purity-n2} are at most a fraction $|\ell|/\DU=1/|f|$ of these two, for every state and
every $X$. Third, the norm and the moments
$\tr\rho_X^n$ are close to their means in a typical realization, as in~\cite{Akers:2022qdl}, so
normalizing $\rho_X$ and averaging its moments do not change the leading order. Dominance at each integer $n\ge2$ does not by itself fix the continuation
to $n=1$: if the spectrum of $\psi_X$ or of $\psi_{\ell rX}$ is far from flat, the minimum must be
taken within each part of the spectrum, and the von Neumann entropy can differ from the formula
below at leading order~\cite{Akers:2020pmf}. We therefore assume that the eigenvalues $\lambda$ of
these marginals, sampled with weight $\lambda$, concentrate: with probability close
to one, $\lvert-\log\lambda-S\rvert$ is small compared with the large entropy scale of the problem.
This holds for flat spectra and for products of many thermal modes, for which the variance of
$-\log\lambda$ is at most one per mode, so that its spread grows only as the square root of the
number of modes. Continuing to $n=1$ then gives
\begin{equation}
  S(\hat\rho_X)\simeq\min\bigl\{S(\psi_X),\ \log|B|+S(\psi_{\ell rX})\bigr\},
  \label{eq:island-min}
\end{equation}
the island formula~\eqref{eq:island-code} with $X$ in place of $R$.

\section{Coarse-graining and scale invariance}
\label{sec:coarse}

Coarse-graining integrates out a shell of Hawking pairs. The pair state of the shell is inserted
into the encoding map: its interior members become fixed inputs of the code, and its exterior
members become part of the black hole.
Section~\ref{sec:coarse-def} constructs the resulting map, states what it preserves, and shows
that for each realization of the code it straightens the lines of the shell. Section~\ref{sec:invariance} follows the shell
through the replica contractions to find how the effective area and the bulk R\'enyi entropy change, and
section~\ref{sec:dynmodel} turns to the dynamical model, in which the black hole that has absorbed
the shell competes with the black hole before the emission.

\subsection{The coarse-grained code}
\label{sec:shells-F}\label{sec:coarse-def}

\paragraph{Factorized shells.} Split the interior partners and the radiation into IR and UV parts,
$r=\rIR\rUV$ and $R=\RIR\RUV$, such that each Hawking pair lies on one side of the split; the
exterior partners of $\rUV$ then lie in $\RUV$. The radiation output splits in the same way,
$\Rt=\RtIR\RtUV$ with $|\RtIR|=|\rIR|$ and $|\RtUV|=|\rUV|$; we take $|\RUV|=|\rUV|$, and in
product bases
$\bra{\MAX}_{\Rt r}=\bra{\MAX}_{\RtIR\rIR}\otimes\bra{\MAX}_{\RtUV\rUV}$. We call the pairs in
$\rUV\RUV$ the \emph{shell}, the pairs in $\rIR\RIR$ the \emph{IR pairs}, and all the modes outside
the shell, including $\ell$, the \emph{IR modes}. The labels anticipate the shells of section~\ref{sec:shells}, which lie at short distance from the
horizon: IR means outside the shell, not low frequency. The argument of section~\ref{sec:invariance} applies to any
factorized shell; in the dynamical model, we take the shell to be the pairs emitted last.
These are outgoing pairs, the ones drawn in figure~\ref{fig:penrose}. The vacuum near the horizon
also contains ingoing pairs that straddle the event horizon; their interior members are among the
infalling modes $\ell$, which enter the unitary, and they are discussed at the end of
section~\ref{sec:invariance}. We assume that the effective state factorizes,
\begin{equation}
  \ket{\psi}=\ket{\phi}_{L\ell\rIR\RIR}\otimes\ket{\chi}_{\rUV\RUV},
  \label{eq:F}
\end{equation}
where the shell state $\chi$ is independent of the state $\phi$ of the IR modes, and both are
independent of the realization of the code. The Hawking state of~\cite{Akers:2022qdl}, a product of an infalling state and an
entangled state of $rR$, obeys~\eqref{eq:F} whenever the latter factorizes between the IR
pairs and the shell; \eqref{eq:F} also allows the IR pairs to be correlated with the infalling
modes. For a free-field product of thermofield-double pairs, any split that keeps both members of
each pair together obeys~\eqref{eq:F} exactly. For wavepackets localized in proper distance,
section~\ref{sec:rindler} states the additional assumption required.

\paragraph{Integrating out the shell.} Insert $\ket\chi$ into the encoding map and count its
exterior partners $\RUV$ as part of the new black hole. The resulting map is
\begin{equation}
  V_\chi\equiv(V\otimes\one_{\RUV})\bigl(\one_{\ell\rIR}\otimes\ket{\chi}_{\rUV\RUV}\bigr):\
  \Hil_\ell\otimes\Hil_{\rIR}\to\Hil_B\otimes\Hil_{\RUV}.
  \label{eq:Vchi}
\end{equation}
We write $B_\chi\equiv B\otimes\RUV$ for the dressed black hole. Let $\rhoUV$ be the reduced density matrix of the shell on
its interior partners $\rUV$, with eigenvalues $\lambda_i$; in the Schmidt basis of the shell,
\begin{equation}
  \rhoUV\equiv\tr_{\RUV}\ket{\chi}\!\bra{\chi}=\sum_i\lambda_i\,\ket{i}\!\bra{i}_{\rUV},\qquad
  \ket{\chi}=\sum_i\sqrt{\lambda_i}\,\ket{i}_{\rUV}\ket{i}_{\RUV}.
  \label{eq:rhoUV}
\end{equation}

\paragraph{Exact properties.} Three properties of $V_\chi$ hold for any linear map $V$, and each
is used below. First, coarse-graining changes the description and not the physics.
Under~\eqref{eq:F}, the definition~\eqref{eq:Vchi} gives, for every realization of the code,
\begin{equation}
  (V\otimes\one_{LR})\bigl(\ket{\phi}\otimes\ket{\chi}\bigr)=(V_\chi\otimes\one_{L\RIR})\ket{\phi},
  \label{eq:exactness}
\end{equation}
so the encoded state has the same norm and the same reduced state on each $X\subseteq L\RIR$ in
both descriptions. Second, the replica calculation needs the moments of $V_\chi^\dagger V_\chi$,
whose matrix elements are the inner products of encoded states. For an orthonormal basis $\ket a$
of the IR input $\ell\rIR$,~\eqref{eq:rhoUV} gives $V_\chi\ket a=\sum_i\sqrt{\lambda_i}\,V\bigl(\ket
a\otimes\ket i_{\rUV}\bigr)\otimes\ket i_{\RUV}$, so
\begin{equation}
  V_\chi^\dagger V_\chi=\sum_i\lambda_i\,\bra{i}_{\rUV}V^\dagger V\ket{i}_{\rUV}
  =\tr_{\rUV}\bigl[V^\dagger V\,(\one_{\ell\rIR}\otimes\rhoUV)\bigr].
  \label{eq:gram}
\end{equation}
This is linear in $\rhoUV$, so in the $n$-th moment the shell enters only through
$\rhoUV^{\otimes n}$; section~\ref{sec:invariance} follows it through the replica contractions in
this way. Third, the construction composes: for two independent shells $\chi_1$ and $\chi_2$,
$(V_{\chi_1})_{\chi_2}=V_{\chi_1\otimes\chi_2}$ up to the order of the output factors, so integrating
out a range of shells at once or one shell at a time gives the same code, and the nested shells of
section~\ref{sec:invariance} define a consistent flow.

\paragraph{Straightening.}
\label{sec:straighten}
The properties above hold for any code. The postselection on maximally entangled pairs gives
more: it determines the coarse-grained code itself, realization by realization.
In the code~\eqref{eq:V}, the interior partners $\rUV$ of the shell never enter the unitary: they
appear only in the postselection $\bra{\MAX}_{\RtUV\rUV}$, which pairs them with the radiation
output $\RtUV$. Since $\bra{\MAX}_{\Rt r}=\bra{\MAX}_{\RtIR\rIR}\otimes\bra{\MAX}_{\RtUV\rUV}$,
inserting $\ket\chi$ therefore replaces this factor of the postselection by an operator from
$\RtUV$ to $\RUV$. Labeling the bases of $\RtUV$, $\rUV$ and $\RUV$ by the Schmidt index
of~\eqref{eq:rhoUV}, in which $\rhoUV$ is diagonal,
\begin{equation}
  \begin{gathered}
  \bigl(\bra{\MAX}_{\RtUV\rUV}\otimes\one_{\RUV}\bigr)\ket{\chi}_{\rUV\RUV}
  =\frac{G_\chi}{|\rUV|},\\
  G_\chi\equiv\sqrt{|\rUV|}\sum_i\sqrt{\lambda_i}\,\ket{i}_{\RUV}\bra{i}_{\RtUV}
  =\sqrt{|\rUV|\,\rhoUV}.
  \end{gathered}
  \label{eq:straighten}
\end{equation}
\begin{figure}[t]
  \centering
  \includegraphics[width=0.902\textwidth]{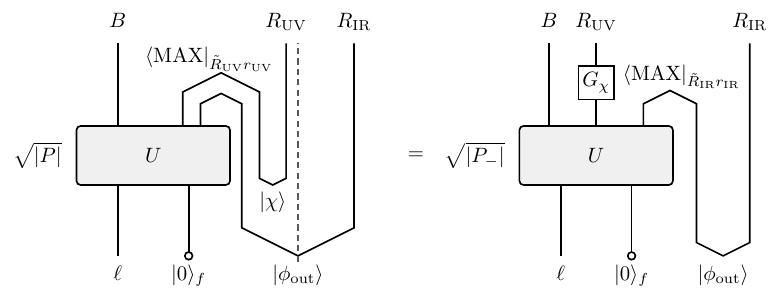}
  \caption{Left: the coarse-grained code $V_\chi$, with the shell $\rUV\RUV$ in the state $\ket\chi$,
  acting on $\ell\rIR$; the IR pairs $\rIR\RIR$ are in the state $\ket{\phi_{\mathrm{out}}}$,
  with $\RIR$ a spectator, and the label
  $\bra{\MAX}_{\RtIR\rIR}$ of their postselection is not shown. The figure shows the case
  $\ket\phi=\ket{\phi_{\mathrm{in}}}_{L\ell}\otimes\ket{\phi_{\mathrm{out}}}_{\rIR\RIR}$
  of~\eqref{eq:F}, with $\ket{\phi_{\mathrm{in}}}$ and the reference $L$ omitted. The dashed line
  through the vertex of $\ket{\phi_{\mathrm{out}}}$ separates the dressed black hole $B\RUV$ from the
  IR radiation $\RIR$. Right: the code $V_-$ of~\eqref{eq:Vminus}, in
  which the shell is not postselected, with normalization $\sqrt{|P_-|}=\sqrt{|P|}/|\rUV|$, where $P_-\equiv\RtIR\rIR$ is the subsystem
  that is still postselected, followed
  by the filter $G_\chi$ of~\eqref{eq:straighten} on the straightened line. The
  two sides are equal for every realization of the code and every $\chi$; $G_\chi$ is unitary if
  and only if the shell is flat, $\rhoUV=\one/|\rUV|$.}
  \label{fig:straighten}
\end{figure}
The postselection carries the shell state from $\rUV$ to $\RtUV$ transposed: in a general basis,
$G_\chi^\dagger G_\chi=|\rUV|\,\rhoUV^{\mathsf T}$. In the Schmidt basis, $\rhoUV$ is real and diagonal, so the transpose
drops out of~\eqref{eq:straighten}. In figure~\ref{fig:straighten}, the line that runs from $\RtUV$ through the postselection, down the interior
partners and up their exterior partners $\RUV$ becomes a straight line with
$G_\chi$ on it. For a \emph{flat} shell, $\ket\chi=\ket{\MAX}_{\rUV\RUV}$, so
$G_\chi=I_{\RtUV\to\RUV}$ and this reduces to the straightening of
figure~\ref{fig:snake}. The other factors of $V$ form the code in which only the IR pairs are
postselected, $V_-:\Hil_\ell\otimes\Hil_{\rIR}\to\Hil_B\otimes\Hil_{\RtUV}$,
\begin{equation}
  V_-\equiv\sqrt{|P_-|}\,\bigl(\bra{\MAX}_{\RtIR\rIR}\otimes\one_{B\RtUV}\bigr)
  \bigl(U\otimes\one_{\rIR}\bigr)\bigl(\one_\ell\otimes\ket0_f\otimes\one_{\rIR}\bigr),
  \label{eq:Vminus}
\end{equation}
with $P_-\equiv\RtIR\rIR$ the postselected subsystem, $|P_-|=|\rIR|^2=|P|/|\rUV|^2$. It uses the same $U$ and has black hole $B\RtUV$, which
$\one_B\otimes G_\chi$ maps to the dressed black hole $B_\chi$: inserting~\eqref{eq:straighten}
into~\eqref{eq:Vchi} gives, for every realization of $U$,
\begin{equation}
  V_\chi=\bigl(\one_B\otimes G_\chi\bigr)\,V_-,\qquad
  G_\chi^\dagger G_\chi=|\rUV|\,\rhoUV .
  \label{eq:closure}
\end{equation}
The coarse-grained code is thus $V_-$, a code of the same kind as $V$ with a larger black hole and a
smaller postselection, followed by the fixed operator $G_\chi$. For a flat shell, $V_\chi$ is $V_-$
itself, and in the global Haar model the ensemble is closed under coarse-graining. Otherwise,
$G_\chi$ is a non-unitary filter, normalized by $\tr(G_\chi^\dagger G_\chi)=|\rUV|$.
Section~\ref{sec:norm} shows that it can make the norm of encoded states fluctuate even when the
IR pairs are maximally entangled, which no code of the form~\eqref{eq:V} does.

\subsection{Scale invariance}
\label{sec:invariance}\label{sec:choice}

Coarse-graining moves the shell from the effective state into the code one replica term at a time,
and in the cyclic term $(\tau,\tau)$ this carries its entanglement spectrum from the bulk entropy into the
effective area. We show this in the global Haar model, under~\eqref{eq:F}, for $X\subseteq L\RIR$
and an integer $n$ with $2\le n\le\min(|\ell|,|\rIR|)$, at every finite $\DU$;
section~\ref{sec:dynmodel} returns to the dynamical model. By~\eqref{eq:exactness}, no moment
$\E\tr\rho_X^n$ changes under coarse-graining, so the content lies in how each moment is split
between the code and the effective state.

\paragraph{Shell factor and term-by-term transfer.}
\label{sec:dressing}
The shell enters each replica term through a single factor. For $\alpha\in\Sym_n$ with cycles of
lengths $n_1,\ldots,n_{C(\alpha)}$,~\eqref{eq:perm-trace} gives
\begin{equation}
  \tr\bigl[T^{(\rUV)}_\alpha\rhoUV^{\otimes n}\bigr]=p_\alpha(\rhoUV),\qquad
  p_\alpha(\rho)\equiv\prod_{i=1}^{C(\alpha)}\tr\rho^{n_i}
  =e^{-\sum_i(n_i-1)S_{n_i}(\rho)}\ \le1 .
  \label{eq:shell-factor}
\end{equation}
Each cycle joins $n_i$ copies of $\rhoUV$ into one trace. We call $p_\alpha(\rhoUV)$ the
\emph{shell factor} of $\alpha$. The two permutations of the island formula are the
extremes of the shell factor, since merging two cycles never increases it,
$\tr\rhoUV^{a+b}\le\tr\rhoUV^{a}\,\tr\rhoUV^{b}$: the identity has $n$ cycles of length one, so $p_e(\rhoUV)=1$, and the cyclic
permutation has one cycle of length $n$, so $p_\tau(\rhoUV)=\tr\rhoUV^n=e^{-(n-1)S_n(\rhoUV)}$.

The Gram identity~\eqref{eq:gram} is linear in $\rhoUV$. Its $n$-th
tensor power, averaged over the code with the shell state as
in~\eqref{eq:F}, gives
$M^\chi_n\equiv\E\bigl[(V_\chi^\dagger V_\chi)^{\otimes n}\bigr]
=\tr_{\rUV^{\otimes n}}\bigl[M_n\bigl(\one_{\ell\rIR}^{\otimes n}\otimes\rhoUV^{\otimes n}\bigr)\bigr]$.
In~\eqref{eq:Wab}, the permutation $\alpha$ acts on all the interior partners,
$T^{(r)}_\alpha=T^{(\rIR)}_\alpha\otimes T^{(\rUV)}_\alpha$, so the trace over the shell leaves
$T^{(\rIR)}_\alpha$ and multiplies each code weight by its shell factor:
\begin{equation}
  M^\chi_n=\sum_{\alpha,\beta\in\Sym_n}W^\chi_{\alpha\beta}\,T^{(\ell)}_\beta\otimes T^{(\rIR)}_\alpha,\qquad
  W^\chi_{\alpha\beta}=p_\alpha(\rhoUV)\,W_{\alpha\beta}.
  \label{eq:dressing}
\end{equation}
The coarse-grained code thus has a moment operator of the form~\eqref{eq:Wab}, with $\rIR$ in place
of $r$. In the effective state, the interior
partners $\rUV$ of the shell are contracted in $Z_{\alpha\beta}[\psi;X]$ along $\alpha$, while their
exterior partners $\RUV$, which are not in $X$, are traced in each replica separately.
Under~\eqref{eq:F}, the same factor appears,
\[
  Z_{\alpha\beta}[\psi;X]=p_\alpha(\rhoUV)\,Z_{\alpha\beta}[\phi;X],
\]
with $Z_{\alpha\beta}[\phi;X]$ defined as in~\eqref{eq:replica-formula} with $\rIR$ in place of $r$.
Every replica term is therefore unchanged,
\begin{equation}
  \begin{aligned}
  \E\tr\rho_X^n&=\sum_{\alpha,\beta\in\Sym_n}W^\chi_{\alpha\beta}\,Z_{\alpha\beta}[\phi;X],\\
  W^\chi_{\alpha\beta}\,Z_{\alpha\beta}[\phi;X]&=W_{\alpha\beta}\,Z_{\alpha\beta}[\psi;X],
  \end{aligned}
  \label{eq:replica-chi}
\end{equation}
where the first equation is the replica formula~\eqref{eq:replica-formula} of the coarse-grained
code, which by~\eqref{eq:exactness} computes the same moments: the shell factor has moved from the effective-state
contraction before coarse-graining to the code weight after it.

\paragraph{Area shift and scale invariance.} The effective area~\eqref{eq:An} compares the diagonal
weights of $\tau$ and $e$. The shell factor is $p_e(\rhoUV)=1$ for the identity and
$p_\tau(\rhoUV)=\tr\rhoUV^n$ for the cyclic permutation, so
\begin{equation}
  \frac{W^\chi_{\tau\tau}/W^\chi_{ee}}{W_{\tau\tau}/W_{ee}}=\tr\rhoUV^{\,n}=e^{-(n-1)S_n(\rhoUV)},
  \label{eq:transfer}
\end{equation}
and the effective area $\mathcal A^\chi_n$ of the coarse-grained code, defined by~\eqref{eq:An} with
the weights $W^\chi$, rises by the R\'enyi entropy of the shell:
\begin{equation}
  \boxed{\ \mathcal A^\chi_n-\mathcal A_n=S_n(\rhoUV)\ }
  \label{eq:area-shift}
\end{equation}
Since $\psi_{\ell rX}=\phi_{\ell\rIR X}\otimes\rhoUV$, the bulk R\'enyi entropy of the island
falls by the same amount, $S_n(\psi_{\ell rX})-S_n(\phi_{\ell\rIR X})=S_n(\rhoUV)$.
The two shifts are equal because they are the same factor $\tr\rhoUV^n$, counted in the code after
coarse-graining and in the state before it. Since also $\psi_X=\phi_X$, both candidates of the
island formula are invariant, the generalized R\'enyi entropy~\eqref{eq:An} and the entropy of $X$:
\begin{equation}
  \boxed{\ \begin{gathered}
  S^\chi_{\mathrm{gen},n}(X)\equiv\mathcal A^\chi_n+S_n(\phi_{\ell\rIR X})
  =\mathcal A_n+S_n(\psi_{\ell rX})\equiv S_{\mathrm{gen},n}(X),\\
  S_n(\phi_X)=S_n(\psi_X)
  \end{gathered}\ }
  \label{eq:Sgen-invariance}
\end{equation}
\paragraph{Check at $n=2$.} At $n=2$, the replica sum~\eqref{eq:purity-n2} is exact, and the transfer
can be read off from it term by term. Since $\psi_{\ell rX}=\phi_{\ell\rIR X}\otimes\rhoUV$ and
$\psi_{rX}=\phi_{\rIR X}\otimes\rhoUV$, both terms with $\alpha=(12)$, the second and the fourth, acquire the factor $\tr\rhoUV^2=e^{-S_2(\rhoUV)}$,
while the two terms with $\alpha=e$ are untouched, so that $\mathcal A^\chi_2=\log|B|+S_2(\rhoUV)$
at any finite $\DU$. This case also sets
the norm variance of section~\ref{sec:norm}.

\paragraph{Running of the effective area.} Consider a family of nested shells $\chi_k$, where $k$
is the inverse cutoff length of the effective description. In the near-horizon
application of section~\ref{sec:rindler}, $\chi_k$ contains the modes between the bare cutoff
$\varepsilon_{\UV}$ and proper distance $1/k$, and it is empty at $k_{\UV}\equiv1/\varepsilon_{\UV}$.
Writing $\rhoUV(k)$ for the reduced state of $\chi_k$ and $\mathcal A_n(k)\equiv\mathcal A^{\chi_k}_n$,
\eqref{eq:area-shift} gives
\begin{equation}
  \mathcal A_n(k)=\log|B|+S_n\bigl(\rhoUV(k)\bigr).
  \label{eq:flow}
\end{equation}
As the cutoff is lowered, more Hawking pairs are absorbed into the encoding map, and the effective
area grows by their entanglement entropy while, by~\eqref{eq:Sgen-invariance}, the generalized
entropy of any subsystem $X$ that lies outside the shell at all the scales compared is unchanged: this is the code
realization of the Susskind--Uglum entropy transfer. The dressed area spectrum~\eqref{eq:omega}
below continues~\eqref{eq:flow} to $n=1$, $\mathcal A_1(k)=\log|B|+S(\rhoUV(k))$, which
section~\ref{sec:shells} identifies with a running Newton constant through the AEHPV dictionary,
comparing its scale dependence with the renormalization of Newton's constant in quantum field
theory.

\paragraph{Spectrum of the dressed horizon.} In the code, the effective area $\log|B|$ is
that of the cut between the black hole, which bounds the island, and the radiation $X$. After
coarse-graining, the exterior partners of the shell lie on the black-hole side as well, so the cut
moves past the shell, to the dressed black hole $B_\chi$. We call it the \emph{dressed horizon};
with the distance assignment of section~\ref{sec:rindler}, it is a stretched horizon in the sense
of~\cite{Susskind:1993if}, placed at the cutoff of the coarse-grained code. Since each replica cycle picks up its own factor
$\tr\rhoUV^{n_i}$, the code transfers the whole entanglement spectrum of the shell, not only its
R\'enyi entropy at one index. For the outgoing shell in the global Haar model,~\eqref{eq:closure}
gives the normalized operator
\begin{equation}
  \omega_\chi\equiv\frac{\one_B\otimes G_\chi^\dagger G_\chi}{\tr\bigl(\one_B\otimes G_\chi^\dagger G_\chi\bigr)}
  =\frac{\one_B}{|B|}\otimes\rhoUV .
  \label{eq:omega}
\end{equation}
With $\DU=|B||r|$ and $\sum_in_i=n$, the code weights~\eqref{eq:Wab} and their dressed
form~\eqref{eq:dressing} read
\[
  W_{\alpha\beta}=\DU^n\,\Wg(\alpha\beta^{-1},\DU)\prod_{i=1}^{C(\alpha)}\tr\Bigl(\frac{\one_B}{|B|}\Bigr)^{n_i},\qquad
  W^\chi_{\alpha\beta}=\DU^n\,\Wg(\alpha\beta^{-1},\DU)\prod_{i=1}^{C(\alpha)}\tr\omega_\chi^{n_i}.
\]
In the replica sum, the black hole thus plays the role of a maximally entangled bond across the cut
of a random tensor network, a flat link in the language of~\cite{Cheng:2022ori}. Coarse-graining
replaces this flat link $\one_B/|B|$ by $\omega_\chi$, whose eigenvalues are $\lambda_i/|B|$, each with
multiplicity $|B|$. The effective area is the
R\'enyi entropy of this \emph{dressed area spectrum}, $\mathcal A^\chi_n=S_n(\omega_\chi)$; it is the normalized
spectrum of $\one_B\otimes G_\chi^\dagger G_\chi$, not that of the reduced state of the dressed black
hole in a given realization. For a flat
shell, the area shift is $\log|\rUV|$ at every $n$; for a thermal shell, with unequal Schmidt
weights, the shift $S_n(\rhoUV)$ depends on the R\'enyi index.
In an algebra with a central area operator, the dressed area spectrum corresponds to an area
operator shifted by the modular Hamiltonian $-\log\rhoUV$ of the shell, whose spread spoils
flatness.
The logarithm of the dimension of the dressed black hole grows by $\log|\rUV|$, its area only by
$S_n(\rhoUV)$; the difference, the R\'enyi divergence $\mathrm{D}_n(\rhoUV\Vert\one/|\rUV|)=\log|\rUV|-S_n(\rhoUV)$ of the
shell from flatness, is carried by the filter~$G_\chi$.

\paragraph{The choice of postselection.} Replacing the shell factor
$\bra{\MAX}_{\RtUV\rUV}$ of the postselection by a general bra
$\bra{\MAX}_{\RtUV\rUV}(O\otimes\one_{\rUV})$, with $O$ acting on $\RtUV$ and the IR factor
kept, turns $\rhoUV$ in the code weights into $\rho^O\equiv O^{\mathsf T}\rhoUV(O^{\mathsf T})^\dagger$.
The mean norm of the encoded state becomes $\tr\rho^O$, while, for $\tr\rho^O>0$, the effective area
absorbs the R\'enyi entropy of the normalized state $\hat\rho^O\equiv\rho^O/\tr\rho^O$ rather than that
of the shell. Requiring unit mean norm for every shell state forces $O$ to be unitary. Requiring
the transfer of $S_n(\rhoUV)$ for every shell state forces the same up to normalization. Both statements are derived in
appendix~\ref{app:choice}, and in both cases the postselection is again maximally entangled.

\paragraph{Ingoing pairs.} So far the shell consisted of outgoing Hawking pairs, whose interior
members enter the code through the postselection. The interior members $\ell_{\mathrm{in}}$ of
ingoing vacuum pairs are instead infalling modes, which enter the unitary, and their exterior
partners $L_{\mathrm{in}}$ lie in $L$ and make the infall mixed. Let the ingoing shell be in a state
$\chi_{\mathrm{in}}$ that factorizes from the rest of the effective state, with reduced state
$\rho_{\mathrm{in}}$ on $\ell_{\mathrm{in}}$, and insert it into the code as in~\eqref{eq:Vchi},
with $L_{\mathrm{in}}$ grouped with the dressed black hole. If $X$ excludes $L_{\mathrm{in}}$, as
$X\subseteq L\RIR$ excludes $\RUV$, the derivation above goes through with $\beta$ in place of
$\alpha$: contracting $\ell_{\mathrm{in}}$ along $\beta$, with $L_{\mathrm{in}}$ traced in each
replica, gives the factor $p_\beta(\rho_{\mathrm{in}})$, which multiplies the code weight
after coarse-graining and the effective-state contraction before it. The effective area involves
only the diagonal weights $W_{ee}$ and $W_{\tau\tau}$, which have $\alpha=\beta$, so an ingoing shell
multiplies $W_{\tau\tau}$ by $\tr\rho_{\mathrm{in}}^n$, as an outgoing shell does. With both shells,
$\mathcal A^\chi_n=\log|B|+S_n(\rhoUV)+S_n(\rho_{\mathrm{in}})$ exactly, and the island $\ell r$
loses the same entropy. Both sectors are absorbed into the effective area, as the two-dimensional
matching of section~\ref{sec:2d}~requires.

\subsection{The dynamical model}
\label{sec:dynmodel}

\begin{figure}[t]
  \centering
  \includegraphics[width=0.668\textwidth]{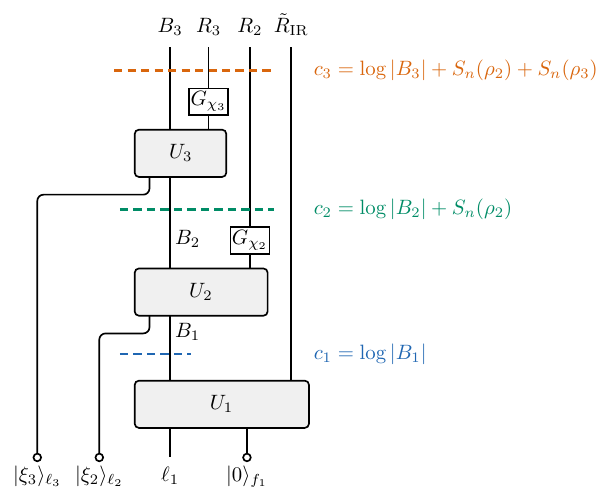}
  \caption{The coarse-grained code for three emissions with a shell of two blocks, $J=3$ and
  $K=2$, and its three competing cuts, labeled by their areas~\eqref{eq:cut-m}. The cut $c_1$
  just before the shell receives nothing from it, the intermediate cut $c_2$ receives the entropy of the
  block emitted at the second step, and the last cut $c_3$, at the dressed horizon, receives that
  of both blocks. The first two steps, with the cuts $c_1$ and $c_2$, form the two-emission code,
  $J=2$ and $K=1$, in which $c_2$ is at the dressed horizon. The output $\RtIR$ is drawn
  before its postselection, which is not shown; $R_2$ and $R_3$, the exterior partners of the shell,
  are the outputs of the filters.}
  \label{fig:cuts}
\end{figure}

In the dynamical model, each block of radiation is emitted by its own unitary, and later
unitaries do not act on the radiation already emitted. At step $m$, the unitary $U_m$ acts on the
black hole $B_{m-1}$ and the newly infalling modes $\ell_m$, and emits the block $\Rt_m$, postselected
with the interior partners $r_m$, together with the black hole $B_m$, so that
$D_m\equiv|B_{m-1}||\ell_m|=|B_m||r_m|$. At the first step, an ancilla $f_1$ in a fixed state,
$B_0\equiv f_1$, forms the black hole, with the formation map of~\cite{Akers:2022qdl}
absorbed into $U_1$. After $J$ steps, the code has
the form~\eqref{eq:V}, with $U=U_J\cdots U_1$, $\ell=\bigotimes_m\ell_m$, $r=\bigotimes_mr_m$ and
$B=B_J$, and the ensemble draws each $U_m$ independently from
the Haar measure. Let the shell consist of the last $K$ of the $J$
blocks, $1\le K<J$, the most recent emissions, which section~\ref{sec:shells} identifies with the
modes closest to the horizon (figure~\ref{fig:cuts} shows $J=3$ and $K=2$). It is in a product state
$\chi=\bigotimes_{j=J-K+1}^{J}\chi_j$, with $\chi_j$ a state of $r_jR_j$, $R_j$ the exterior
partners of $r_j$, and $\rho_j\equiv\tr_{R_j}\ket{\chi_j}\!\bra{\chi_j}$, so that
$S_n(\rhoUV)=\sum_jS_n(\rho_j)$. The earlier blocks are the IR pairs, and the infalling modes of the
shell steps are in fixed pure states $\ket{\xi_m}$.

The straightening~\eqref{eq:straighten} does not involve the unitary, so it applies to each block of
the shell. The dressing~\eqref{eq:dressing} and the transfer~\eqref{eq:replica-chi} carry over as
well, with one permutation for each block: they need only an expansion in permutation operators on
the shell, which follows from the invariance of the ensemble under unitary rotations of each block.
What changes are the code weights, so the question is whether the effective area~\eqref{eq:An} of
the coarse-grained code is still $\log|B_J|+S_n(\rhoUV)$, the value that the global Haar model
gives for any finite dimensions~\eqref{eq:area-shift}.

\paragraph{A bound from the order of emission.} The effective area cannot always be
$\log|B_J|+S_n(\rhoUV)$. For a pure infalling state and maximally entangled IR pairs, the
IR radiation $\RIR$ and the black hole $B_{J-K}$ are in a pure state after the first $J-K$
steps, so the state of $\RIR$ has rank at most $|B_{J-K}|$. The later steps act only on the rest
and cannot raise the Schmidt rank across $\RIR$, although they can change its normalized spectrum,
so $S_n(\hat\rho_{\RIR})\le\log|B_{J-K}|$ for every realization and every shell. An island
formula whose only
area is $\log|B_J|+S_n(\rhoUV)$ can violate this bound. For two emissions, $J=2$ and $K=1$, with
$X=\RIR$ and a flat shell, it gives $\min\{\log|\rIR|,\log|B_1|+\log|\ell_2|\}$, since
$|B_2||r_2|=|B_1||\ell_2|$. This exceeds $\log|B_1|$ once $|\rIR|>|B_1|$ and $|\ell_2|>1$. The island must therefore be able to end at a black hole that preceded the shell, as in
figure~\ref{fig:cuts}. The global Haar model has no such black hole, since a single unitary acts on
all the inputs. Without infall after the first emission, $|\ell_m|=1$ for $m\ge2$, the two models coincide: each later
unitary acts only on the black-hole output of the previous one and is absorbed into it by the
invariance of the Haar measure, and the effective area is $\log|B_J|+S_n(\rhoUV)$ at every $n$ and
for any finite dimensions.

\paragraph{Coarse-graining the dynamical code.} Let $V^{(J-K)}$ be the code after the first $J-K$
steps and $\tilde U_m\equiv U_m(\one_{B_{m-1}}\otimes\ket{\xi_m}_{\ell_m})$, an isometry from
$B_{m-1}$ to $B_m\Rt_m$, for the steps of the shell, whose infalling modes are thus fixed, so that
$V_\chi$ acts on the earlier infalling modes and $\rIR$. Straightening the shell blocks gives
\begin{equation}
  V_\chi=\bigl(\one_{B_J}\otimes G_\chi\bigr)\,\tilde U_J\cdots\tilde U_{J-K+1}\,V^{(J-K)},
  \label{eq:closure-dyn}
\end{equation}
with $G_\chi=\bigotimes_jG_{\chi_j}$. For flat shells, $G_\chi$ is unitary, so the coarse-grained
code is the code $V^{(J-K)}$ before the shell was emitted, followed by an isometry, and
$V_\chi^\dagger V_\chi=V^{(J-K)\dagger}V^{(J-K)}$ for every realization. For other shells, the filter
prevents this cancellation.

What the filter leaves is an operator on the black hole of the earlier code. By~\eqref{eq:closure-dyn},
\begin{equation*}
  V_\chi^\dagger V_\chi=V^{(J-K)\dagger}Q_\chi V^{(J-K)},\qquad
  Q_\chi\equiv\tilde U^\dagger\bigl(\one_{B_J}\otimes G_\chi^\dagger G_\chi\bigr)\tilde U
  =|B_J||\rUV|\,\tilde U^\dagger\omega_\chi\tilde U,
\end{equation*}
where $\tilde U\equiv\tilde U_J\cdots\tilde U_{J-K+1}$ is the isometry of the shell steps and
$\omega_\chi$ is the dressed area spectrum~\eqref{eq:omega}, here
$(\one_{B_J}/|B_J|)\otimes\rho_{J-K+1}\otimes\cdots\otimes\rho_J$. So $Q_\chi$ is a positive operator on
$B_{J-K}$, the dressed area spectrum pulled back by the shell steps, and it is the identity for flat
shells: coarse-graining replaces the identity on the last black hole of $V^{(J-K)}$ by $Q_\chi$.

In the replica sum of $V^{(J-K)}$, the black hole $B_{J-K}$ enters only through the traces of its
identity, a factor $|B_{J-K}|$ for each cycle of $\alpha$, the output pairing of the last
step before the shell. Since the shell steps are drawn independently of the earlier ones, coarse-graining replaces
this factor by $\Phi^\chi(\alpha)\equiv\E\prod_i\tr Q_\chi^{n_i}$, with $n_i$ the cycle lengths of
$\alpha$, and leaves the rest of the replica sum unchanged. We therefore define the effective area of
$V_\chi$ as
\begin{equation}
  \mathcal A^\chi_n=\frac{1}{1-n}\log\frac{\Phi^\chi(\tau)}{\Phi^\chi(e)}
  =\frac{1}{1-n}\log\frac{\E\tr Q_\chi^{\,n}}{\E\bigl[(\tr Q_\chi)^n\bigr]}.
  \label{eq:A-spectral}
\end{equation}
When a single step precedes the shell, $J-K=1$, $V^{(1)}$ is a global Haar code, this factor is the only one in
which $W_{\tau\tau}$ and $W_{ee}$ differ, and~\eqref{eq:A-spectral} is the effective
area~\eqref{eq:An} of $V_\chi$ exactly. Appendix~\ref{app:dynmodel} evaluates $\Phi^\chi$. For flat
shells, it gives $\mathcal A^\chi_n=\log|B_{J-K}|$, the area of the black hole
before the shell was emitted. Since $|B_{J-K}|=|B_J||\rUV|/\prod_{m=J-K+1}^J|\ell_m|$, this is $\log|B_J|+S_n(\rhoUV)$ only without infall; with infall, it is smaller,
by the logarithm of the dimension of the infalling modes. In the global
Haar model, where $V_\chi={(\one_B\otimes G_\chi)V_-}$ by~\eqref{eq:closure}, the same steps give
$Q_\chi=|B||\rUV|\,\omega_\chi$ on the black hole $B\RtUV$ of $V_-$, which is not random,
and~\eqref{eq:A-spectral} gives $\mathcal A^\chi_n=S_n(\omega_\chi)$, which is~\eqref{eq:area-shift}. In the dynamical model, $Q_\chi$ is random, and
$\mathcal A^\chi_n$ is set by its averaged moments rather than by a fixed spectrum.

\paragraph{Two emissions.} Let the shell be the block of the second emission, $J=2$ and $K=1$, as
in the first two steps of figure~\ref{fig:cuts}, and let $X\subseteq L\RIR$. In the global Haar
model, the interior partners of both blocks carry one permutation, and the replica sum gives the
island formula~\eqref{eq:island-min}, whose only island ends at the final black hole and contains
all the partners. In the dynamical model, the partners of the two blocks carry separate
permutations, so the contraction can change from the cyclic $\tau$ to the identity $e$ at $B_1$ as
well as at $B_2$: the island can end at either black hole. For an integer $n\ge2$, large black holes and
$|\ell_2|\gg1$, we keep three contributions to the replica sum: the no-island term and
two island terms. How each contraction determines its island is
explained under ``Several emissions'' below. At $n=2$, the remaining terms are small for $|f_1|\gg1$,
as we show in appendix~\ref{app:dynmodel}. For $n\ge3$, we have not bounded all of them, and we assume that they do not
change the leading order. With the approximations of section~\ref{sec:replica} for the normalized
state, this gives the estimate, already before coarse-graining,
\begin{equation}
  S_n(\hat\rho_X)\simeq\min\bigl\{S_n(\psi_X),\ \log|B_1|+S_n(\psi_{\ell\rIR X}),\
  \log|B_2|+S_n(\psi_{\ell\rIR\rUV X})\bigr\}.
  \label{eq:islands-two}
\end{equation}
The minimum thus selects the location of the island. The middle term,
absent from~\eqref{eq:island-min}, is the island that ends at $B_1$, before the shell: it contains
the infalling modes and only the earlier partners, and for $X=\RIR$, with pure infall and maximally
entangled IR pairs, it restores the bound $S_n(\hat\rho_{\RIR})\le\log|B_1|$. The black hole $B_1$ enters only as the location of the island's
boundary, not as a system present at later times. The two island terms are the cuts $c_1$ and
$c_2$ of figure~\ref{fig:cuts}.

Coarse-graining leaves every candidate in~\eqref{eq:islands-two} unchanged. Under~\eqref{eq:F},
the bulk term of the cut $c_2$ is $S_n(\psi_{\ell\rIR\rUV X})=S_n(\phi_{\ell\rIR X})+S_n(\rhoUV)$,
and coarse-graining moves $S_n(\rhoUV)$ into its area, by~\eqref{eq:replica-chi}; the cut $c_1$
crosses no shell partner and is unchanged. What changes is how the candidates are grouped. After
coarse-graining, the two island terms share the island $\ell\rIR$ and its bulk term
$S_n(\phi_{\ell\rIR X})$, so they differ only in their areas, $\log|B_1|$ and
$\log|B_2|+S_n(\rhoUV)$, and at leading order the effective area of the coarse-grained code is the
smaller of the two, both contributing at a tie: the dressed horizon dominates if $S_n(\rhoUV)<\log(|B_1|/|B_2|)$, the decrease of $\log|B|$ in
the second emission, and the earlier cut otherwise. In the second case, the effective area is
$\log|B_1|$ and does not contain $S_n(\rhoUV)$; this is not a failure of scale invariance, since the entropy of the shell has moved
into the area of a cut that does not dominate.

Exact results confirm this. For a flat shell, $\mathcal A^\chi_n=\log|B_1|$ at every $n$, as shown
below~\eqref{eq:A-spectral}, whereas
coarse-graining the same shell in the global Haar model gives
$\log|B_2|+\log|\rUV|=\log D_2=\log|B_1|+\log|\ell_2|$: the earlier cut dominates, with an area
smaller by $\log|\ell_2|$ because of the modes $\ell_2$ that fell in after the first emission. For a general shell, with
purity $\muUV\equiv\tr\rhoUV^2$, the two-copy Haar average over $U_2$ in~\eqref{eq:A-spectral},
carried out in appendix~\ref{app:dynmodel}, gives exactly
\begin{equation}
  e^{-\mathcal A^\chi_2}=\frac{|B_2|(D_2-|B_1|)+\muUV(|B_1|D_2-1)}{|B_2|(|B_1|D_2-1)+\muUV(D_2-|B_1|)}.
  \label{eq:area-two-step}
\end{equation}
It reduces to $1/|B_1|$ for a flat shell, and to the global Haar value $\muUV/|B_2|$ without infall
after the first emission, $|\ell_2|=1$. For large black holes, it
separates into the two cuts,
\begin{equation}
  e^{-\mathcal A^\chi_2}\simeq\Bigl(1-\frac{1}{|\ell_2|}\Bigr)e^{-\log|B_1|}
  +e^{-[\log|B_2|+S_2(\rhoUV)]}.
  \label{eq:two-terms-seq}
\end{equation}
From $n=3$ on, contractions in which the shell block carries part of the cyclic permutation add
cross terms. These do not change the leading exponent, although near a crossing they can contribute
at the same order, by an amount that depends on the shell spectrum. Appendix~\ref{app:dynmodel} gives them at $n=3$.

\paragraph{Several emissions.} With several shell blocks, the island can end at the black hole of
any intermediate emission (figure~\ref{fig:cuts}). Write $r_{\le m}$ for $\rIR$ together with the shell partners emitted up
to step $m$. The island term whose cut is at $B_m$ is
\begin{equation}
  \begin{gathered}
  S^{(m)}_{\mathrm{gen},n}(X)\equiv\log|B_m|+S_n(\psi_{\ell r_{\le m}X})=c_m(n)+S_n(\phi_{\ell\rIR X}),\\
  c_m(n)\equiv\log|B_m|+\sum_{j=J-K+1}^{m}S_n(\rho_j),\qquad J-K\le m\le J,
  \end{gathered}
  \label{eq:cut-m}
\end{equation}
and coarse-graining moves the sum from the bulk term into the area $c_m(n)$ of the cut, leaving each
$S^{(m)}_{\mathrm{gen},n}$ unchanged. The cut just before the shell, at $B_{J-K}$, receives none of the shell's entropy, and the last cut receives
all of it: its area $c_J(n)=\log|B_J|+S_n(\rhoUV)$ is that of the dressed horizon. The cut at
$B_m$ has a smaller area than the one at $B_{m-1}$ if $S_n(\rho_m)<\log(|B_{m-1}|/|B_m|)$. Without infall at step $m$, it never has a larger one, since
$\log(|B_{m-1}|/|B_m|)=\log|r_m|\ge S_n(\rho_m)$. With the Hawking flux in two dimensions, it always does,
as section~\ref{sec:newton} shows. The cuts in~\eqref{eq:cut-m} are only those from $B_{J-K}$ onward; if several
emissions precede the shell, cuts at the black holes before $B_{J-K}$ can also compete in the entropy of $X$.

Averaging each $\tilde U_m$ in $\Phi^\chi(\alpha)$ with~\eqref{eq:weingarten} pairs the replicas of its
outputs, the black hole $B_m$ and the
radiation $\Rt_m$, by a permutation $\alpha_m$, which is summed over. Appendix~\ref{app:dynmodel} thus
writes $\Phi^\chi(\alpha)$ of~\eqref{eq:A-spectral} exactly as a sum over chains
$\vec\alpha=(\alpha_{J-K},\alpha_{J-K+1},\ldots,\alpha_J)$ that start at $\alpha_{J-K}=\alpha$, with a
factor for each step that depends on $\alpha_{m-1}$ and $\alpha_m$. For fixed integer $n\ge2$ and fixed $K$, with
$|\ell_m|\gg1$ in the shell steps, that is $D_m\gg|B_{m-1}|$, the constant chain $(e,\ldots,e)$
dominates $\Phi^\chi(e)$, and relative to it the chain $(\tau,\ldots,\tau,e,\ldots,e)$ of
$\Phi^\chi(\tau)$ whose last $\tau$ is $\alpha_m$, which corresponds to the cut at $B_m$, has weight
$e^{-(n-1)c_m(n)}$. We prove in appendix~\ref{app:dynmodel} that no chain has a larger weight than the largest of
these. At leading order in the black-hole entropies,~\eqref{eq:A-spectral}
therefore gives
\begin{equation}
  \mathcal A^\chi_n\simeq\min_{J-K\le m\le J}c_m(n),
  \label{eq:two-cuts}
\end{equation}
the smallest of the areas in~\eqref{eq:cut-m}. The exact expression~\eqref{eq:A-spectral} continues to
$n=1$, but this evaluation of it is derived only at integer $n\ge2$.

Each of these chains also shows where the island ends. In the description before coarse-graining, the shell
partner $r_j$ is in the island if $\alpha_j=\tau$ and outside it if $\alpha_j=e$. The chain that changes
from $\tau$ to $e$ at $B_m$ therefore gives the island that ends at $B_m$ and contains $\ell\rIR$ and the
shell partners emitted up to step $m$, which is the island term~\eqref{eq:cut-m}.

\paragraph{Scale invariance in the dynamical model.} Coarse-graining leaves every candidate of the
island formula unchanged, as in the global Haar model, and only regroups them inside the effective
area. The running~\eqref{eq:flow} is that of the dressed horizon. For the near-horizon shells of
section~\ref{sec:shells}, lowering $k$ adds recently emitted
blocks to the shell, and the dressed-horizon cut runs as in the global Haar model while
the earlier cuts compete with it. The cut just before the shell restores the bound
$S_n(\hat\rho_{\RIR})\le\log|B_{J-K}|$, as the middle term of~\eqref{eq:islands-two} does for two emissions.

\section{Norm fluctuations}
\label{sec:noniso}\label{sec:norm}\label{sec:history}

Unlike the scale invariance of section~\ref{sec:invariance}, which has counterparts in isometric
codes~\cite{Gesteau:2023hbq,Dong:2025rg}, the fluctuations of the norm of an encoded state are
specific to non-isometric codes: an isometric code preserves the norm exactly. This section asks
how they depend on the cutoff. For a normalized product state $\rho=\rho_\ell\otimes\rhoIR$ of the
interior IR modes $\ell\rIR$, the norm of the encoded
state and its variance over the code are
\begin{equation}
  N^\chi_\rho\equiv\tr\bigl(V_\chi^\dagger V_\chi\,\rho\bigr),\qquad
  \Var N^\chi_\rho\equiv\E\bigl(N^\chi_\rho\bigr)^2-\bigl(\E N^\chi_\rho\bigr)^2.
  \label{eq:Nchi-norm}
\end{equation}
We write $\mu_Z\equiv\tr\rho_Z^2$ for the purity of a state $\rho_Z$.

Coarse-graining does not change the norm of a given physical state: by~\eqref{eq:exactness},
$N^\chi_\rho$ is the norm of $\rho\otimes\rhoUV$ in the original code, in every realization. The two
codes differ in the inputs they allow. In the original code, the shell can be in any state. After
coarse-graining, it is fixed in the state $\chi$, and only the state $\rho$ of the IR modes can be
chosen. With every pair in $\ket{\MAX}$, the
original code is exactly isometric~\eqref{eq:hawking}. With the shell fixed in a state that is not
flat and only the IR pairs in $\ket{\MAX}$, the norm can fluctuate. We ask how large its variance can
be when $\chi$ is fixed and $\rho$ varies.

\paragraph{Thermal shells.} The moments of the norm follow from the dressing~\eqref{eq:dressing}, as derived in
appendix~\ref{app:proofs}:
the $n$-th moment is the replica sum of the dressed weights $W^\chi_{\alpha\beta}$ against
permutations of $\rho^{\otimes n}$. The mean norm is one by~\eqref{eq:first-moment}, and the
variance comes from the four contractions at $n=2$. For a pure infalling state,
$\rho=\ket\xi\!\bra\xi_\ell\otimes\rhoIR$, it is set by a
generalized R\'enyi-2 entropy of the input,
\begin{equation}
  \Var N^\chi_\rho=\frac{\DU\,e^{-S^\chi_{\mathrm{gen},2}[\rho]}-1}{\DU+1},\qquad
  S^\chi_{\mathrm{gen},2}[\rho]\equiv\mathcal A^\chi_2+S_2(\rho).
  \label{eq:var-Sgen2}
\end{equation}
When $\DU e^{-S^\chi_{\mathrm{gen},2}[\rho]}\gg1$, the variance is $e^{-S^\chi_{\mathrm{gen},2}[\rho]}$
to leading order, as for the static code of~\cite{Akers:2022qdl}. Here $S^\chi_{\mathrm{gen},2}[\rho]=\log|B|+S_2(\rhoIR\otimes\rhoUV)$, so,
since $\DU=|B||r|$, the numerator of~\eqref{eq:var-Sgen2} is $|r|\muIR\muUV-1$. The variance therefore vanishes
if and only if $\rhoIR\otimes\rhoUV$ is maximally mixed. The norm is then one in every realization, in
agreement with~\eqref{eq:hawking}. The largest variance over all $\rho$ changes with the cutoff, through the
R\'enyi-2 area $\mathcal A_2(k)$ of~\eqref{eq:flow}. It occurs for pure infall and pure $\rhoIR$,
where~\eqref{eq:var-Sgen2} equals
${(\DU e^{-\mathcal A^\chi_2}-1)/(\DU+1)}\simeq|B|^{-1}e^{-S_2(\rhoUV)}$ if $|r|\muUV\gg1$.

The size of these fluctuations is controlled by $|B|$, not by $|P|$ or $|f|$. Without a shell, the largest
variance is $(|r|-1)/(|B||r|+1)$, for pure infall and pure $\rhoIR$. If $|r|\to\infty$ at fixed $|B|$ and
$|\ell|$, then $|P|=|r|^2$ and $|f|=|B||r|/|\ell|$ also grow without bound, but this variance tends to
$1/|B|$ and not to zero.

With any infalling state, the four contractions combine into
$(\DU\mu_\ell-1)(|r|\muIR\muUV-1)/(\DU^2-1)$, as in~\eqref{eq:var-product}. This reduces
to~\eqref{eq:var-Sgen2} at $\mu_\ell=1$, and both factors grow with the purities, so the variance is
largest for pure infall and pure $\rhoIR$. For
maximally entangled IR pairs, $\muIR=1/|\rIR|$, and this becomes
\begin{equation}
  \Var N^\chi_\rho=\frac{(\DU\mu_\ell-1)\bigl(|\rUV|\muUV-1\bigr)}{\DU^2-1}
  =\frac{(\DU\mu_\ell-1)\bigl(e^{\mathrm{D}_2(\rhoUV\Vert\one/|\rUV|)}-1\bigr)}{\DU^2-1}.
  \label{eq:var-hawking}
\end{equation}
As for~\eqref{eq:var-Sgen2}, the second factor vanishes only when all the interior partners are
maximally mixed, here for a flat shell, $\rhoUV=\one/|\rUV|$; the first vanishes only for $|f|=1$
and maximally mixed infall, since $\DU\mu_\ell\ge\DU/|\ell|=|f|$. Otherwise, the norm fluctuates
by an amount set by the R\'enyi-2 divergence of the shell from flatness,
$\mathrm{D}_2(\rhoUV\Vert\one/|\rUV|)=\log|\rUV|-S_2(\rhoUV)$. As we saw in
section~\ref{sec:invariance}, the filter carries this divergence.

\paragraph{Emission history.} To see whether the norm fluctuations depend on when the shell was
emitted, we stop the evaporation after a given step and take the shell to be the block just emitted, which is nearest
to the horizon. We then compare different steps. We take all earlier pairs to be maximally entangled, so that only
the shell has a nontrivial spectrum. In both models, the norm $N^\chi_\rho$ is then the overlap
$|\rUV|\tr[\rhoUV\,\rho_0]$ of the shell state with the state $\rho_0$ in which the radiation
$\RtUV$ of the shell is emitted. Its variance, which we compute in appendix~\ref{app:proofs}, is
\begin{equation}
  \Var N^\chi_\rho=\frac{(D\bar\mu_{\mathrm{in}}-1)\bigl(|\rUV|\muUV-1\bigr)}{D^2-1},
  \label{eq:var-emission}
\end{equation}
where $D$ and $\bar\mu_{\mathrm{in}}$ are the dimension and the mean purity of the input of the unitary that
emitted the shell. The second factor depends only on the state of the shell, so the time of emission enters
only through $D$ and $\bar\mu_{\mathrm{in}}$. In the global Haar model,
a single unitary $U$ emits all the blocks, with $D=\DU$ and $\bar\mu_{\mathrm{in}}=\mu_\ell$ as in~\eqref{eq:var-hawking}, so the variance is the same
whichever block is the shell. In the dynamical model, each block is emitted by its own unitary, which acts on the black
hole left by the earlier emissions. With pure infall, a shell emitted first comes from a pure input,
$\bar\mu_{\mathrm{in}}=1$. A shell emitted second, after a block of maximally entangled IR pairs, comes from
$B_1$ together with fresh pure infall. Since $U_1$ leaves $B_1R_1$ in a Haar-random pure state,
$B_1$ is mixed, and this input has the mean purity of $B_1$,
$\bar\mu_{\mathrm{in}}=\bar\mu_{B_1}=(|B_1|+|r_1|)/(|B_1||r_1|+1)$~\cite{Lubkin:1978,Page:1993df}. At equal $D$, $|\rUV|$ and shell
spectrum, the second shell therefore has a smaller variance, by the factor $(D\bar\mu_{B_1}-1)/(D-1)$. The
norm fluctuations thus depend on when the shell was emitted, not only on its state.

\section{Near-horizon entropy and gravitational matching}
\label{sec:shells}\label{sec:frequency}

This section applies the entropy transfer of section~\ref{sec:coarse} to gravity, for a shell made of
the pairs nearest to the horizon. In the AEHPV dictionary, $\mathcal A_1(k)$ plays the role of the area
in Planck units, so at fixed geometric area $A$ we define the running coupling of the code by
$\mathcal A_1(k)\equiv A/4G_k$. By~\eqref{eq:flow}, its change from the bare scale is the entropy of the shell,
\begin{equation}
  \frac{A}{4G_k}-\frac{A}{4G_{k_{\UV}}}=S\bigl(\rhoUV(k)\bigr),
  \label{eq:matching}
\end{equation}
in the global Haar model. In the dynamical model of section~\ref{sec:dynmodel}, the same holds for the area $c_J(1)$ of
the dressed-horizon cut. When the shell contains the ingoing pairs, $S(\rho_{\mathrm{in}}(k))$ is added, as in
section~\ref{sec:invariance}.

Whether~\eqref{eq:matching} runs in the ultraviolet depends on which pairs form the shell. For free fields
in the Unruh state, neglecting greybody factors, the outgoing sector is a product of thermofield-double
pairs at the Hawking temperature $T_H$, one for each mode of definite frequency
$\omega$~\cite{Hawking:1975vcx,Unruh:1976db}. A cutoff in frequency gives no ultraviolet running: modes with
$\omega\gg T_H$ are almost unoccupied, so the pairs above a cutoff $\omega_c$ carry an entropy that is
exponentially small in $\omega_c/T_H$. A cutoff in distance from the horizon does.
The wavepackets nearest to the horizon were emitted most recently, because the distance of a wavepacket falls
exponentially with its retarded time of emission. This holds both at fixed exterior time and on the time slice of
figure~\ref{fig:penrose}, near the point where it crosses the future horizon. In section~\ref{sec:coarse-def}, too, the
pairs integrated out first are those emitted last.

\subsection{Near-horizon shells}
\label{sec:rindler}\label{sec:2d}

\paragraph{Definition of the shell.} Near the horizon, the metric in $d$ spacetime dimensions is that of
Rindler space, $\dd s^2=-y^2\dd t^2+\dd y^2+\dd\mathbf{x}_\perp^2$. Here $y$ is the proper distance from the
horizon, much smaller than the Schwarzschild radius $r_s$, $t$ is the Rindler time, $\mathbf{x}_\perp$ are the
$d-2$ transverse coordinates, and $A=\int\dd^{d-2}x_\perp$ is the horizon area ($A=1$ in $d=2$, where the
horizon is a point). The code is defined at a cutoff $\varepsilon_{\UV}$,
and at scale $k$ the modes in $\varepsilon_{\UV}<y<1/k$ are integrated out: their exterior
part is $\RUV$ and its mirror image behind the horizon $\rUV$. The matter is $N_s$ free, minimally coupled real scalars
of mass $m$, with $\varepsilon_{\UV}\ll m^{-1}\ll r_s$ in $d=4$. In $d=2$, we take them massless; the outgoing
modes are then right-moving, with central charge $c_R$, and the ingoing modes left-moving, with central
charge $c_L$, where $c_L=c_R=c=N_s$. By the Bisognano--Wichmann
theorem~\cite{Bisognano:1975ih}, the vacuum restricted to $y>0$ is thermal with respect to the boost
generator, denoted $K_{\mathrm{boost}}$, each boost mode being paired with its mirror in a thermofield-double state. On the slice of figure~\ref{fig:penrose}, we take $y>0$ to be the local Rindler
wedge at the point where the slice crosses the horizon, with the field in the local vacuum there, so that
the partner of an outgoing mode is its mirror image on the slice, at the same distance behind the
horizon. We let $\rUV\RUV$
consist of boost-mode wavepackets of a fixed width in $\zeta\equiv\log(y/\varepsilon_{\UV})$, so that the factorization
of the shell takes the following form.

\begin{hypothesisH}
For $\log(1/k\varepsilon_{\UV})\gg1$, the pairs $\rUV\RUV$ are jointly in one pure state, which is the
same for every state of the IR modes, and uncorrelated with everything else, up to corrections localized
at the outer edge $y=1/k$.
\end{hypothesisH}
\noindent Hypothesis~H concerns the effective state $\psi$ of all the modes, with $\psi_X$ its reduced state
on $X$. If the shell factorizes exactly, as in~\eqref{eq:F}, integrating it out lowers the bulk entropy by
$S(\rhoUV)$. In general, for a set $Y$ of IR modes, the bulk entropy falls by
\begin{equation}
  S(\psi_{\rUV Y})-S(\psi_Y)=S(\psi_{\rUV})-I(\rUV{:}Y),
  \label{eq:H-test}
\end{equation}
with $I$ the mutual information. This differs from $S(\rhoUV)$ if the shell is correlated with the IR modes,
so that $I\neq0$, or if its own state $\psi_{\rUV}$ is not $\rhoUV$. Under hypothesis~H, both effects come only
from the outer edge. They need not be small, but section~\ref{sec:newton} assumes that they add no logarithm
of the cutoff. The replica contractions in the previous sections need more than a small $I(\rUV{:}Y)$ for
one $Y$: they need the shell to be in one pure state for all states of the IR modes, as hypothesis~H says.

The code has finite dimensions, while each field mode can hold any number of quanta. We therefore truncate
the occupation number of each mode in the shell far above its thermal value, and remove the truncation at
fixed $|B|$. The dimension $|\rUV|$ then diverges, but the shift $S_n(\rhoUV)$ of the effective area stays
finite: the shell is thermal, not maximally mixed, so the added states have exponentially small probabilities.
The off-diagonal contractions, treated in appendix~\ref{app:offdiag}, become negligible as
$|f|=|B||r|/|\ell|$ grows. If the shell also contains ingoing pairs, $|\ell|$ grows as well, and we take
the limit with $|f|\gg1$.

\paragraph{R\'enyi entropies.} Under hypothesis~H, we assign a thermal state to the exterior modes $\RUV$, in the
range $\varepsilon_{\UV}<y<1/k$. This state is $e^{-2\pi K_{\mathrm{boost}}}/Z(2\pi)$, with the boost generator
restricted to the range and $Z(\theta)\equiv\tr e^{-\theta K_{\mathrm{boost}}}$ the partition function at
inverse boost temperature $\theta$. Its R\'enyi entropies are
\begin{equation}
  S_n=\frac{\log Z(2\pi n)-n\log Z(2\pi)}{1-n}.
  \label{eq:Sn-Z}
\end{equation}
Factoring $y^2$ out of the metric maps the range to a region of $\mathbb{R}\times\mathbb{H}^{d-1}$, where
$\mathbb{H}^{d-1}$ is hyperbolic space. There $Z(\theta)$ is an ordinary thermal partition
function~\cite{Casini:2011kv,Klebanov:2011uf}. We keep the extensive part of $S_n$, the \emph{bulk
thermal contribution} $S^{\mathrm{th}}_n$. The reduced vacuum state of a finite range is thermal under
$K_{\mathrm{boost}}$ only away from its edges~\cite{Casini:2011kv,Cardy:2016fqc}, and the difference
belongs to the edge contributions.

\paragraph{Two dimensions.} The hyperbolic space $\mathbb{H}^1$ is a line, and
$\zeta=\log(y/\varepsilon_{\UV})$ is the distance along it. On this line, the shell occupies an interval of length
$\log(k_{\UV}/k)$, where ${k_{\UV}=1/\varepsilon_{\UV}}$. For a conformal field
theory~\cite{Holzhey:1994we,Calabrese:2004eu}, the extensive part $S^{\mathrm{th}}_n$ is proportional to this length.
With both the outgoing and the ingoing pairs in the shell,
\begin{equation}
  S^{\mathrm{th}}_n=\frac{(c_L+c_R)(n+1)}{24n}\log\frac{k_{\UV}}{k}.
  \label{eq:2d-shell}
\end{equation}
The $c_R$ term comes from the outgoing pairs. Near the horizon, the distance of an outgoing mode at a given time
depends on its retarded time $u$ as ${y\propto e^{-2\pi T_Hu}}$. A unit of ${\zeta=\log(y/\varepsilon_{\UV})}$ therefore
corresponds to a retarded time $1/2\pi T_H$. Per unit retarded time, the $c_R$ term is then
$\frac{\pi c_RT_H}{12}{(1+\frac1n)}$, the R\'enyi entropy that the Hawking flux
carries~\cite{Hawking:1975vcx,Fabbri:2005mw}.

The $c_L$ term comes from the ingoing pairs. We showed in section~\ref{sec:invariance} that, in the global Haar model,
integrating them out raises the effective area by their R\'enyi entropy, just as for the outgoing pairs. Both terms are
needed to match Newton's constant in section~\ref{sec:newton}, where $A/4G_N$ runs by $c/6$ per unit of $\log(k_{\UV}/k)$. At $n=1$, each
term gives half of this.

Equation~\eqref{eq:2d-shell} is not the entanglement entropy of the region $\varepsilon_{\UV}<y<1/k$. With the same
proper-distance cutoff at both ends, that entropy grows twice as fast with $\log(k_{\UV}/k)$. Half of it is
entanglement across the horizon, between the two members of each pair. This half is~\eqref{eq:2d-shell}, which
coarse-graining moves into the effective area. The other half is entanglement across the outer edge $y=1/k$, with modes that are not
integrated out.

\paragraph{Four dimensions.} The partition function on $\mathbb{R}\times\mathbb{H}^3$ is known at any boost
temperature~\cite{Fursaev:1997th}. Per scalar, to order $m^2$, $\log Z(2\pi n)/A=\int_{\varepsilon_{\UV}}^{1/k}\dd y\,
\bigl[1/(720\pi n^3y^3)-m^2/(48\pi ny)\bigr]$. For $k\gg m$, \eqref{eq:Sn-Z} then gives
\begin{equation}
  \frac{S^{\mathrm{th}}_n}{A}=N_s\Bigl[\frac{1}{1440\pi}\Bigl(1+\frac1n+\frac1{n^2}+\frac1{n^3}\Bigr)\bigl(k_{\UV}^2-k^2\bigr)
  -\frac{n+1}{48\pi n}\,m^2\log\frac{k_{\UV}}{k}\Bigr].
  \label{eq:4d-flow}
\end{equation}
The first term is a power of the cutoff; at $n=1$, it is 't~Hooft's brick-wall entropy~\cite{tHooft:1984kcu}. The
second is logarithmic, like~\eqref{eq:2d-shell}; at $n=1$, it is the mass-dependent area
term~\cite{Demers:1995dq,Larsen:1995ax}.

Only the coefficient of the logarithm is reliable. Hypothesis~H allows corrections at the outer edge $y=1/k$. They are of
the order of the edge's area in hyperbolic space, $Ak^2$, so they can change the coefficient of $k^2$ in the first term.
The logarithm instead comes from the whole range $\varepsilon_{\UV}<y<1/k$, and we assume that the edge does not add to it.

Unlike in two dimensions, the outgoing modes do not escape. At distance $y$, the local temperature is
$1/2\pi y$, so typical modes have energy and transverse momentum of order $1/y$. Their angular momentum is then of order
$r_s/y\gg1$, and the potential barrier reflects them. They return as ingoing modes, so~\eqref{eq:4d-flow} counts the two as
one mode. The radiation output $\RtUV$ therefore models the thermal atmosphere of the horizon, not asymptotic radiation.

\subsection{Newton's constant and the matching}
\label{sec:newton}\label{sec:insert}

In the code, $A/4G_k$ changes by the thermal entropy $S^{\mathrm{th}}_1$ of the shell, as in~\eqref{eq:matching}. In gravity,
$A/4G_N$ changes by the entropy $S^{>k}_1$ of the fluctuations that are integrated out, as we recall below. The two entropies have
different cutoffs, but their logarithmic terms are known to agree. In these terms, the area term of the code thus runs like the
inverse Newton constant.

\paragraph{Newton's constant.} On a fixed geometry, the partition function $Z$ of the scalars is given by
$\log Z=-\frac{N_s}{2}\log\det(-\nabla^2+m^2)$, with $\nabla^2$ the Laplacian. We write this as an integral over the proper time $s$ of the heat kernel
$e^{s\nabla^2}$~\cite{Susskind:1994sm,Jacobson:1994iw,Demers:1995dq,Larsen:1995ax,Solodukhin:2011gn,Jacobson:2012ek} and keep
only $\varepsilon_{\UV}^2<s<k^{-2}$,
\begin{equation*}
  \log Z^{>k}=\frac{N_s}{2}\int_{\varepsilon_{\UV}^2}^{k^{-2}}\frac{\dd s}{s}\,e^{-m^2s}\,\tr e^{s\nabla^2}.
\end{equation*}
A proper time $s$ corresponds to momenta of order $s^{-1/2}$, so $Z^{>k}$ contains the fluctuations with momenta
between $k$ and $k_{\UV}=1/\varepsilon_{\UV}$. On any smooth geometry with Ricci scalar $\Ric(x)$, the trace of the heat kernel has the
small-$s$ expansion~\cite{Vassilevich:2003xt}
\begin{equation*}
  \tr e^{s\nabla^2}=\frac{1}{(4\pi s)^{d/2}}\int\dd^dx\,\sqrt g\,\Bigl(1+\frac{s\Ric}{6}+\dots\Bigr),
\end{equation*}
where the dots stand for terms with higher powers or derivatives of the curvature.
The Euclidean gravitational action contains the Einstein--Hilbert term
$-\frac{1}{16\pi G_N}\int\dd^dx\,\sqrt g\,\Ric$. In the expansion above, only the term with $\Ric$ has this form, so its
coefficient in $\log Z^{>k}$ is added to $1/16\pi G_N$. Multiplying by $16\pi$, we find
\begin{equation}
  \frac{1}{\GN{k}}=\frac{1}{\GN{k_{\UV}}}+\frac{N_s}{3}\int_{\varepsilon_{\UV}^2}^{k^{-2}}\frac{\dd s}{s\,(4\pi s)^{(d-2)/2}}\,e^{-m^2s}.
  \label{eq:Ggrav}
\end{equation}
Here $\GN{k}$ is Newton's constant at scale $k$, and $\GN{k_{\UV}}$ is its bare value. In two dimensions, $1/G_N$ stands for $\Phi_0/G_N$, with
$\Phi_0$ the constant part of the dilaton.

\paragraph{R\'enyi entropy of the fluctuations.} In Euclidean signature, the Rindler time becomes an angle around the horizon.
The partition function $Z(2\pi n)$ in~\eqref{eq:Sn-Z} is then that on a cone of total angle $2\pi n$, with its tip at the
horizon. On this cone, the trace of the heat kernel is $n$ times that in flat space, plus a term from the
tip~\cite{Kabat:1995eq,Fursaev:1994ea}:
\begin{equation*}
  \tr e^{s\nabla^2}\Big|_{2\pi n}=n\,\tr e^{s\nabla^2}\Big|_{2\pi}
  +\frac{1}{12}\Bigl(\frac1n-n\Bigr)\frac{A}{(4\pi s)^{(d-2)/2}}.
\end{equation*}
The first term cancels in~\eqref{eq:Sn-Z}. The second gives the R\'enyi entropy $S^{>k}_n$ of the fluctuations above the
scale $k$,
\begin{equation}
  \begin{aligned}
  S^{>k}_n&=\frac{\log Z^{>k}(2\pi n)-n\log Z^{>k}(2\pi)}{1-n}
  =\frac{1/n-n}{1-n}\,\frac{N_sA}{24}\int_{\varepsilon_{\UV}^2}^{k^{-2}}\frac{\dd s}{s\,(4\pi s)^{(d-2)/2}}\,e^{-m^2s}\\
  &=\frac{n+1}{2n}\,\Delta\Bigl(\frac{A}{4G_N}\Bigr),\qquad
  \Delta\Bigl(\frac{A}{4G_N}\Bigr)\equiv\frac{A}{4\GN{k}}-\frac{A}{4\GN{k_{\UV}}}.
  \end{aligned}
  \label{eq:Sn-window}
\end{equation}
The last step uses~\eqref{eq:Ggrav}, which contains the same integral.

At $n=1$, this is the Susskind--Uglum identity~\cite{Susskind:1994sm,Larsen:1995ax,Kabat:1995eq}: the entropy of the
fluctuations equals the change of $A/4G_N$. At $n\neq1$, a change of $1/G_N$ gives only one part of the R\'enyi entropy. To see
this, we write~\eqref{eq:Sn-window} as
\begin{equation*}
  S^{>k}_n=\Delta\Bigl(\frac{A}{4G_N}\Bigr)+\frac{1-n}{2n}\,\Delta\Bigl(\frac{A}{4G_N}\Bigr).
\end{equation*}
The first part comes from the Einstein--Hilbert term. It is the same for every $n$, because a cone with a smoothed tip has
$\int\dd^dx\,\sqrt g\,\Ric=4\pi(1-n)A$ and~\eqref{eq:Sn-Z} divides by $1-n$. The second part depends on $n$, so a change of
$1/G_N$ does not produce it~\cite{Fursaev:1994ea}.

\paragraph{Comparison.} We now compare the entropies $S^{\mathrm{th}}_n$ and $S^{>k}_n$. Both cover the scales from $k_{\UV}$ to
$k$, but their cutoffs are of different kinds, so the two need not be equal. The cutoff of the thermal entropy
$S^{\mathrm{th}}_n$ is on the distance from the horizon, $\varepsilon_{\UV}<y<1/k$. The cutoff of $S^{>k}_n$ is on the Euclidean
proper time, $\varepsilon_{\UV}^2<s<k^{-2}$, and this entropy is not that of a set of Lorentzian modes~\cite{Jacobson:2012ek}. We
include both outgoing and ingoing pairs in the shell. It is known that the two entropies then agree for every $n$ in the terms
logarithmic in the cutoff, in two dimensions~\cite{Kabat:1995eq,Cardy:2016fqc} and in four~\cite{Fursaev:1997th}.

For $d=2$ and $m=0$, the integral in~\eqref{eq:Sn-window} can be computed exactly. With $c_L+c_R=2N_s$
in~\eqref{eq:2d-shell}, the two entropies are equal for every $n$:
\begin{equation}
  S^{>k}_n=S^{\mathrm{th}}_n=\frac{(n+1)N_s}{12n}\log\frac{k_{\UV}}{k}.
  \label{eq:compare-2d}
\end{equation}
For $d=4$ and $k\gg m$, the integral can be computed to order $m^2$. The two entropies, from~\eqref{eq:Sn-window}
and~\eqref{eq:4d-flow}, are then
\begin{equation}
  \begin{aligned}
  S^{>k}_n&=N_sA\Bigl[\frac{n+1}{96\pi n}\,\bigl(k_{\UV}^2-k^2\bigr)-\frac{n+1}{48\pi n}\,m^2\log\frac{k_{\UV}}{k}\Bigr],\\
  S^{\mathrm{th}}_n&=N_sA\Bigl[\frac{1}{1440\pi}\Bigl(1+\frac1n+\frac1{n^2}+\frac1{n^3}\Bigr)\bigl(k_{\UV}^2-k^2\bigr)
  -\frac{n+1}{48\pi n}\,m^2\log\frac{k_{\UV}}{k}\Bigr].
  \end{aligned}
  \label{eq:compare-4d}
\end{equation}
The logarithms agree for every $n$. The power terms do not agree: at $n=1$, their coefficients are $1/48\pi$ and
$1/360\pi$. They depend on how the cutoff is imposed. We call the terms that grow with $\log k$ \emph{universal}: everything that runs
in two dimensions, and the mass term in four.

\paragraph{Running of the area term.} We can now compare the running of the area term with that of Newton's constant. In the
global Haar model, integrating out the shell between $k_{\UV}$ and $k$ changes $A/4G_k$ by the entropy $S^{\mathrm{th}}_1$ of the
shell, as in~\eqref{eq:matching}. In gravity, integrating out the fluctuations between the same scales changes $A/4\GN{k}$ by
their entropy $S^{>k}_1$, as in~\eqref{eq:Sn-window}. By~\eqref{eq:compare-2d} and~\eqref{eq:compare-4d}, the universal terms of
the two entropies are equal. In these terms, the two changes are therefore equal:
\begin{equation}
  \frac{A}{4G_k}-\frac{A}{4G_{k_{\UV}}}=\frac{A}{4\GN{k}}-\frac{A}{4\GN{k_{\UV}}}=
  \begin{cases}
    \dfrac{c}{6}\log\dfrac{k_{\UV}}{k}&(d=2),\\[2.2ex]
    -\dfrac{N_sAm^2}{24\pi}\log\dfrac{k_{\UV}}{k}&(d=4).
  \end{cases}
  \label{eq:running}
\end{equation}
The area term of the code thus runs like $1/G_N$. When the island term dominates and its bulk entropy is
subleading, this area term is the entropy of the dressed black hole.

At $n\neq1$, the effective area rises by the R\'enyi entropy $S^{\mathrm{th}}_n$ of the shell. In the universal terms, this
equals $S^{>k}_n$, which by~\eqref{eq:Sn-window} is $(n+1)/2n$ times the change of $A/4G_N$. The effective area therefore runs
like $1/G_N$ only at $n=1$. We return to this in section~\ref{sec:discussion}.

\paragraph{Assumption about the outer edge.} The matching~\eqref{eq:running} assumes more than hypothesis~H. In the code, the
area term gains the entropy $S(\rhoUV)$ of a factorized shell. In the field theory, the bulk entropy falls by the
amount~\eqref{eq:H-test}, which differs from $S(\rhoUV)$ by two effects of the outer edge. One is the mutual information
$I(\rUV{:}Y)$ of the shell with the IR modes $Y$. The other is the change $S(\psi_{\rUV})-S(\rhoUV)$ of the shell's own
entropy. We assume that neither of them contributes to the universal terms.

Hypothesis~H does not imply this, because an effect of the edge $y=1/k$ can still grow with $\log k$. An example is the
sharp interval $\varepsilon_{\UV}<y<1/k$ in two dimensions. Its mutual information with the adjacent region $y>1/k$ comes from
the edge, but it grows as $\frac c3\log(1/k)$ at a fixed regulator~\cite{Calabrese:2004eu}. This arises from
correlations at all distances between the regulator and $1/k$. The shell consists instead of smooth wavepackets, whose width at the
edge is of order $1/k$, so we expect no such logarithm. Section~\ref{sec:discussion} describes a check.

\paragraph{Limitation: the dynamical model.} The matching~\eqref{eq:running} holds in the global Haar model, which has a single
cut. In the dynamical model, the effective area~\eqref{eq:two-cuts} is the smallest of the areas $c_m(n)$ of several cuts. The
area of the dressed-horizon cut, $m=J$, changes by the entropy of the whole shell, as in~\eqref{eq:matching}. The area of a fixed
earlier cut, at $B_m$ with $m<J$, receives only the entropy of the shell blocks emitted up to step $m$. The ingoing pairs do not
contribute to these areas, since section~\ref{sec:dynmodel} takes the infalling modes of the shell steps to be pure. We now show
that, for the Hawking flux in two dimensions, the dressed-horizon cut does not have the smallest area.

By~\eqref{eq:cut-m}, the areas of successive cuts differ by
\begin{equation}
  c_m(n)-c_{m-1}(n)=S_n(\rho_m)-\Delta_m,\qquad \Delta_m\equiv\log\frac{|B_{m-1}|}{|B_m|}.
  \label{eq:cut-diff}
\end{equation}
Here $S_n(\rho_m)$ is the R\'enyi entropy of the block emitted at step $m$, and $\Delta_m$ is the entropy that the black hole
loses in this step. The same comparison decides which islands dominate in~\cite{Hollowood:2021grey,Gyongyosi:2023map}.

We evaluate~\eqref{eq:cut-diff} for the Hawking flux and neglect the energy of the infalling modes. At $n=1$, the difference is
nonnegative by the generalized second law. In two dimensions without greybody factors, it is positive at every $n$. There the
flux carries the energy $\pi c_RT_H^2/12$ per unit retarded time. By the first law, $\Delta_m$ is the energy of the block
divided by $T_H$. With the R\'enyi entropy of the flux from section~\ref{sec:2d}, a block emitted during a retarded time $u_m$
has
\begin{equation*}
  \Delta_m=\frac{1}{T_H}\cdot\frac{\pi c_RT_H^2}{12}\,u_m,\qquad
  S_n(\rho_m)=\frac{\pi c_RT_H}{12}\Bigl(1+\frac1n\Bigr)u_m=\Bigl(1+\frac1n\Bigr)\Delta_m.
\end{equation*}
The difference~\eqref{eq:cut-diff} is therefore $\Delta_m/n>0$, so the areas increase with $m$. The minimum
in~\eqref{eq:two-cuts} is then the area of the cut just before the shell,
\begin{equation}
  \mathcal A^\chi_n\simeq c_{J-K}(n)=\log|B_{J-K}|.
  \label{eq:earliest-cut}
\end{equation}
This is the area of the black hole before the shell was emitted, and it contains no entropy of the shell. In the
dynamical model, the area that changes by the entropy of the shell, as in~\eqref{eq:matching}, is therefore not the effective
area but the area of the dressed horizon.

For $n\ge2$, this order of the cuts does not hold in general. For a blackbody flux in four dimensions, with energy proportional
to $T_H^4$, the first law and~\eqref{eq:Sn-Z} give $S_n(\rho_m)=\frac13(1+\frac1n+\frac1{n^2}+\frac1{n^3})\Delta_m$. This is
$\frac58\Delta_m$ at $n=2$ and smaller for larger $n$. The areas then decrease with $m$, and the dressed-horizon cut has
the smallest one. This happens because $|B_m|$ in the code does not depend on the energy radiated. If energy is
conserved, as in the refined model of~\cite{Gyongyosi:2023map}, the later emissions are isometries. They cannot change the
entropies of $\RIR$, so the cut just before the shell dominates at every $n$.

\section{Discussion}
\label{sec:discussion}
We have asked how a change of cutoff redistributes the generalized entropy of a non-isometric code between the area term and the
bulk entropy. The cutoff is lowered by integrating out a shell of near-horizon pairs. In every realization of the code, this
straightens their lines through the postselection. The interior partners drop out, and the exterior partners become outputs of
the unitary, up to a filter set by the state of the shell. They are then counted as part of the black hole, so the entanglement
of the shell moves from the bulk entropy to the area term.

In the global Haar model, the new code is one of the same kind with a larger black hole, followed by the filter. The effective
area is then that of the dressed horizon. It rises by the R\'enyi entropy $S_n(\rhoUV)$ of the shell, and the bulk R\'enyi entropy
falls by the same amount. The generalized R\'enyi entropy is therefore unchanged~\eqref{eq:Sgen-invariance}, at every integer
$n\ge2$ and by continuation at $n=1$. With outgoing and ingoing pairs in the shell, the effective area runs at $n=1$ like the
inverse Newton constant, in the terms logarithmic in the cutoff~\eqref{eq:running}.

In the dynamical model, the same transfer holds for each candidate island, but the black holes of earlier emissions compete
with the dressed black hole. For the Hawking flux at $n=1$, the cut just before the shell has the smallest area in any dimension,
by the generalized second law. In two dimensions, this holds at every $n$, so the effective area contains no shell entropy. It is
therefore the area of the dressed horizon, not the effective area, that runs like the inverse Newton constant. For $d=2$, its
coefficient at $n=1$ is half of that in~\eqref{eq:running}, because only the outgoing pairs contribute.

Coarse-graining does not change the
norm of a given physical state, but it fixes the state of the shell. If every pair is maximally
entangled, the original code preserves the norm exactly. If only the IR pairs are, and the shell is fixed in a
state that is not flat, the filter can make the norm fluctuate.

The scale invariance~\eqref{eq:Sgen-invariance} is exact if the shell factorizes from the IR modes.
Interactions~\cite{DeWolfe:2023iuq,Kim:2022pfp} or late infalling matter can spoil this factorization, because the state of the
shell then depends on that of the IR modes. The matching to Newton's constant needs more. The size of the running
comes from field theory, not from the code, so we have not derived the Wilsonian flow of gravity. The matching also assumes that
the outer edge of the shell adds no logarithm. A free-field
computation with wavepackets could check this assumption. It would compute the decrease~\eqref{eq:H-test} of the bulk entropy at a
fixed regulator, and test whether this differs from $S(\rhoUV)$ by a term in $\log k$.

For a thermal shell, the effective area depends on the R\'enyi index $n$, so it runs like $1/G_N$ only at $n=1$. By contrast,
a fixed-area state in gravity has a flat entanglement spectrum at leading semiclassical
order~\cite{Akers:2018fow,Dong:2018seb}, with the same R\'enyi entropy at every $n$. Dong and Marolf argued that holographic
codes keep this flatness at one loop, so other effects must cancel the thermal contribution of the modes that are integrated
out~\cite{Dong:2019piw}. Whether the $n$-dependence found here survives in a full gravitational treatment is open.

It is also open whether the codes along the flow have a limit as the cutoff is removed, as the algebras
of~\cite{Akers:2026cont} do, and how the filter enters this limit.

\acknowledgments

JB is a member of the Korea Research Network for Theoretical Physics and thank the other members for helpful discussions. The author used Claude (Anthropic) and ChatGPT (OpenAI) for assistance with writing and revising the text, preparing figures, checking
calculations and searching the literature. The author takes full responsibility for the content of this paper.

\newpage
\appendix
\section{Replica moments in the global Haar model}
\label{app:moments}\label{app:proof-thm1}

\subsection{Permutation operators and the Weingarten function}
\label{app:perm}\label{app:largeD}

\paragraph{Permutation operators.} Following the indices around each cycle of $\pi$, the $i$-th of length $n_i$,
gives, for every operator $\rho$,
\begin{equation}
  \tr\bigl[T_\pi\,\rho^{\otimes n}\bigr]=\prod_{i=1}^{C(\pi)}\tr\rho^{n_i},\qquad
  \text{in particular}\quad\tr\bigl[T_\tau\,\rho^{\otimes n}\bigr]=\tr\rho^n,
  \label{eq:perm-trace}
\end{equation}
and on $(\mathbb{C}^d)^{\otimes n}$, for any dimension $d$, $\tr[T_\sigma T_{\sigma'}]=d^{C(\sigma\sigma')}$.
For $d\ge n$, the $T_\sigma$ are linearly independent, since they map $\ket{1,2,\ldots,n}$ to
distinct basis states.

\paragraph{The Weingarten formula.} Write $\mathbf i=(i_1,\ldots,i_n)$ for an index of
$n$ copies of a space, and $\ket{\mathbf i}=\ket{i_1}\otimes\cdots\otimes\ket{i_n}$. For $U$ Haar
random on a space of dimension $\DU\ge n$, the Weingarten formula~\cite{Collins:2002qc,Collins:2004jm} is
\begin{equation}
  \E\prod_{k=1}^nU_{i_kj_k}\bar U_{i'_kj'_k}
  =\sum_{\alpha,\beta\in\Sym_n}\Wg(\alpha\beta^{-1},\DU)\,
  \bra{\mathbf i'}T_\alpha\ket{\mathbf i}\,\bra{\mathbf j'}T_\beta\ket{\mathbf j},
  \label{eq:weingarten}
\end{equation}
where $\Wg$ depends only on the cycle type of its argument. By~\eqref{eq:Tsigma},
\begin{equation*}
  \bra{\mathbf i'}T_\alpha\ket{\mathbf i}=\prod_k\delta_{i'_ki_{\alpha^{-1}(k)}}=\prod_k\delta_{i_ki'_{\alpha(k)}},
\end{equation*}
so $\alpha$ pairs the row
indices of the factors $U$ with those of the factors $\bar U$, and $\beta$ pairs their column indices.

\paragraph{The Weingarten function as an inverse.} Let $\Gamma$ be the $n!\times n!$ matrix of
overlaps of the permutation operators on $(\mathbb{C}^{\DU})^{\otimes n}$,
$\Gamma_{\sigma\sigma'}\equiv\tr[T_\sigma^\dagger T_{\sigma'}]=\DU^{C(\sigma^{-1}\sigma')}$; for
$n\le\DU$, the $T_\sigma$ are linearly independent and $\Gamma$ is invertible. The matrix $\Wg$ with
entries $\Wg(\alpha\beta^{-1},\DU)$ is the inverse of $\Gamma$. To see this, let $X$ be an operator
on $(\mathbb{C}^{\DU})^{\otimes n}$, multiply \eqref{eq:weingarten} by $\bra{\mathbf j}X\ket{\mathbf j'}$, and sum over $\mathbf j$ and $\mathbf j'$.
Since $\sum_{\mathbf j,\mathbf j'}\bra{\mathbf j'}T_\beta\ket{\mathbf j}\bra{\mathbf j}X\ket{\mathbf j'}
=\tr[T_\beta X]$, this gives
\begin{equation*}
  \E\,\bra{\mathbf i}U^{\otimes n}XU^{\dagger\otimes n}\ket{\mathbf i'}
  =\sum_{\alpha,\beta}\Wg(\alpha\beta^{-1},\DU)\,\tr\bigl[T_\beta X\bigr]\,\bra{\mathbf i'}T_\alpha\ket{\mathbf i}.
\end{equation*}
Now take $X=T^\dagger_\sigma$. It only permutes identical tensor factors, so it commutes with
$U^{\otimes n}$, and the left side is $\bra{\mathbf i}T^\dagger_\sigma\ket{\mathbf i'}$ for every $U$.
A permutation matrix is real, so this is $\bra{\mathbf i'}T_\sigma\ket{\mathbf i}$, the same kind of
matrix element as on the right, where $\tr[T_\beta T^\dagger_\sigma]=\Gamma_{\sigma\beta}$. Hence
\begin{equation*}
  \bra{\mathbf i'}T_\sigma\ket{\mathbf i}
  =\sum_\alpha\Bigl[\sum_\beta\Wg(\alpha\beta^{-1},\DU)\,\Gamma_{\sigma\beta}\Bigr]
  \bra{\mathbf i'}T_\alpha\ket{\mathbf i}.
\end{equation*}
The $T_\alpha$ are linearly independent, so the coefficients agree,
$\sum_\beta\Wg(\alpha\beta^{-1},\DU)\,\Gamma_{\sigma\beta}=\delta_{\alpha\sigma}$. Since
$C(\pi^{-1})=C(\pi)$, $\Gamma$ is symmetric, $\Gamma_{\sigma\beta}=\Gamma_{\beta\sigma}$, and this is
$\Wg\,\Gamma=\one$.

\paragraph{Sum of the Weingarten function.} Since $\Gamma_{\sigma\sigma'}$ depends only on
$\sigma^{-1}\sigma'$, every row of $\Gamma$ has the same sum,
\begin{equation*}
  \sum_{\sigma'}\Gamma_{\sigma\sigma'}=\sum_{\pi\in\Sym_n}\DU^{C(\pi)}\equiv(\DU)_n.
\end{equation*}
To evaluate it, note that every $\pi\in\Sym_n$ arises exactly once from a permutation $\pi'$ of
the letters $1,\ldots,n-1$ by inserting the letter $n$: either as a new cycle $(n)$, so that
$C(\pi)=C(\pi')+1$, or directly after one of the $n-1$ letters in the cycle notation of $\pi'$, so
that $C(\pi)=C(\pi')$. For example, inserting $3$ after $1$ in $(12)$ gives $(1\,3\,2)$. Each $\pi'$
therefore contributes $(\DU+n-1)\DU^{C(\pi')}$, and with $(\DU)_1=\DU$,
\begin{equation*}
  (\DU)_n=\sum_{\pi'\in\Sym_{n-1}}(\DU+n-1)\,\DU^{C(\pi')}=(\DU+n-1)\,(\DU)_{n-1}
  =\DU(\DU+1)\cdots(\DU+n-1),
\end{equation*}
the rising factorial of $\DU$.
With $\vec 1$ the vector whose entries are all $1$, the equal row sums say that
$\Gamma\vec 1=(\DU)_n\vec 1$, and applying $\Wg=\Gamma^{-1}$ gives $\Wg\,\vec 1=(\DU)_n^{-1}\vec 1$,
that is,
\begin{equation}
  \sum_{\pi\in\Sym_n}\Wg(\pi,\DU)=(\DU)_n^{-1}=\DU^{-n}F_n,\qquad
  F_n\equiv\prod_{k=0}^{n-1}\frac{\DU}{\DU+k}.
  \label{eq:wg-sum}
\end{equation}

\paragraph{Large $\DU$.} At fixed $n$ and large $\DU$, the inverse of $\DU^{-n}\Gamma$ can be expanded
about the identity. Since $C(\pi)=n-|\pi|$,
$\Gamma_{\sigma\sigma'}=\DU^n\,\DU^{-|\sigma^{-1}\sigma'|}$: the diagonal entries are $\DU^n$, and
every off-diagonal entry is smaller by at least $1/\DU$.
Writing $\Gamma=\DU^n(\one+E)$, with $E$ the off-diagonal part, and expanding the inverse,
$\Wg=\DU^{-n}(\one-E+E^2-\cdots)$, gives
\begin{equation}
  \Wg(e,\DU)=\DU^{-n}\bigl[1+O(\DU^{-2})\bigr],\qquad
  \Wg(\pi,\DU)=O\bigl(\DU^{-n-|\pi|}\bigr)\quad\text{for }\pi\ne e,
  \label{eq:wg-large}
\end{equation}
because $|\pi|$ is the minimal number of transpositions whose product is $\pi$, so
$|\sigma^{-1}\sigma''|\le|\sigma^{-1}\sigma'|+|\sigma'^{-1}\sigma''|$, and a product of entries of $E$
leading from $e$ to $\pi$ is at most of order $\DU^{-|\pi|}$, while one leading from $e$ back to $e$
has at least two factors.

\subsection{The global Haar code}
\label{app:haar-code}

\paragraph{Derivation of~\eqref{eq:Wab}.} In~\eqref{eq:weingarten}, we label the rows of $U$ by
$(b,s)$, for its output $B\otimes\Rt$, and its columns by $(a,c)$, for its input $\ell\otimes f$,
where $b$, $s$, $a$ and $c$ label orthonormal bases of $B$, $\Rt$, $\ell$ and $f$, and $s$ also
labels the basis of $r$ that $\bra{\MAX}_{\Rt r}$ carries to $\Rt$. The postselection contributes
$|r|^{-1/2}$ and the normalization $\sqrt{|P|}=|r|$, so
$V\ket{a,s}=\sqrt{|r|}\sum_bU_{(b,s),(a,0)}\ket b$, and
\begin{equation*}
  \bra{\mathbf a',\mathbf s'}M_n\ket{\mathbf a,\mathbf s}
  =|r|^n\sum_{\mathbf b}\E\prod_{k=1}^nU_{(b_k,s_k),(a_k,0)}\,\bar U_{(b_k,s'_k),(a'_k,0)}.
\end{equation*}
A permutation of the copies of $B\otimes\Rt$ permutes the copies of $B$ and of $\Rt$ separately, so
in~\eqref{eq:weingarten}
\begin{equation*}
  \bra{\mathbf b,\mathbf s'}T_\alpha\ket{\mathbf b,\mathbf s}
  =\bra{\mathbf b}T^{(B)}_\alpha\ket{\mathbf b}\,\bra{\mathbf s'}T^{(r)}_\alpha\ket{\mathbf s},\qquad
  \bra{\mathbf a',\mathbf 0}T_\beta\ket{\mathbf a,\mathbf 0}=\bra{\mathbf a'}T^{(\ell)}_\beta\ket{\mathbf a},
\end{equation*}
the second because the ancilla state $\ket{\mathbf 0}$ is invariant under permutations. The sum over
$\mathbf b$ gives $\tr T^{(B)}_\alpha=|B|^{C(\alpha)}$, so
\begin{equation*}
  M_n=\sum_{\alpha,\beta}|r|^n|B|^{C(\alpha)}\,\Wg(\alpha\beta^{-1},\DU)\;
  T^{(\ell)}_\beta\otimes T^{(r)}_\alpha,
\end{equation*}
which is~\eqref{eq:Wab}. Since $n\le|\ell|\le\DU$, the results of
appendix~\ref{app:perm} apply.

\paragraph{Code weights at large $\DU$.} With $|r|=\DU/|B|$, the code weights are
$W_{\alpha\beta}=|B|^{C(\alpha)-n}\DU^n\Wg(\alpha\beta^{-1},\DU)$, and by~\eqref{eq:wg-large} they
approach $\delta_{\alpha\beta}|B|^{C(\alpha)-n}$: each transposition separating $\alpha$ from $\beta$
suppresses the weight by a factor $1/\DU$.

\paragraph{The replica formula.}
\label{app:replica-formula} Write $\tr\rho_X^n=\tr[T^{(X)}_\tau\rho_X^{\otimes n}]$ by~\eqref{eq:perm-trace} and insert
$\rho_X=\tr_{B\bar X}[(V\otimes\one_{LR})\ket\psi\!\bra\psi(V^\dagger\otimes\one_{LR})]$ in each copy.
The partial traces over the copies of $B$ and $\bar X$ combine with the overall trace, and
because the operator $\one_B^{\otimes n}\otimes T^{(X)}_\tau\otimes\one_{\bar X}^{\otimes n}$ acts trivially on the
copies of $B$, cyclicity of the trace moves $(V^\dagger)^{\otimes n}$ next to $V^{\otimes n}$:
\begin{equation}
  \tr\rho_X^n=\tr\Bigl[\bigl((V^\dagger V)^{\otimes n}\otimes T^{(X)}_\tau\otimes\one_{\bar X}^{\otimes n}\bigr)
  \bigl(\ket\psi\!\bra\psi\bigr)^{\otimes n}\Bigr].
  \label{eq:replica-step}
\end{equation}
Averaging and inserting~\eqref{eq:Wab} gives~\eqref{eq:replica-formula}. For $X=\emptyset$, the
same steps give the moments of the norm.

\paragraph{Off-diagonal terms at $n=2$.}
\label{app:offdiag}
The island formula~\eqref{eq:island-min} keeps only the identity and cyclic contractions of the
replica sum. At $n=2$, the other two are the negative terms of~\eqref{eq:purity-n2}, and the bound
below shows that they are negligible for $|f|\gg1$ whatever the state, as used in
section~\ref{sec:entropy} and in the limits of section~\ref{sec:rindler}. Relative to the two
positive terms, they are
\begin{equation*}
  \delta_X=\frac{\tr\psi_{\ell X}^2+\tr\psi_{rX}^2/|B|}{\DU\,\bigl(\tr\psi_X^2+\tr\psi_{\ell rX}^2/|B|\bigr)}.
\end{equation*}
For $A\ge0$ on $\Hil_\ell\otimes\Hil_{rX}$ or $\Hil_\ell\otimes\Hil_{r\bar X}$, the
Cauchy--Schwarz inequality gives
$\tr(\tr_\ell A)^2\le|\ell|\tr A^2$. Applied to $\psi_{\ell rX}$, it gives
$\tr\psi_{rX}^2\le|\ell|\tr\psi_{\ell rX}^2$, and applied to $\psi_{\ell r\bar X}$, since the total state
is pure, $\tr\psi_{\ell X}^2=\tr\psi_{r\bar X}^2\le|\ell|\tr\psi_{\ell r\bar X}^2=|\ell|\tr\psi_X^2$.
Hence $\delta_X\le|\ell|/\DU=1/|f|$ for every state and every $X$.

\paragraph{Pure infall.}
\label{app:pure}
If the infalling state is pure and in a product with the rest,
$\ket\psi=\ket\xi_\ell\otimes\ket{\psi'}$, every $T^{(\ell)}_\beta$ acts trivially on its copies,
and only the sum of the code weights over $\beta$ enters. Since $\beta\mapsto\alpha\beta^{-1}$ is a
bijection of $\Sym_n$,~\eqref{eq:wg-sum} and $|r|=\DU/|B|$ give
\begin{equation}
  w_\alpha\equiv\sum_\beta W_{\alpha\beta}=|r|^n|B|^{C(\alpha)}(\DU)_n^{-1}=|B|^{C(\alpha)-n}F_n,
  \label{eq:walpha}
\end{equation}
and the replica formula~\eqref{eq:replica-formula} becomes a single sum with positive weights,
\begin{equation}
  \E\tr\rho_X^n=\sum_{\alpha\in\Sym_n}w_\alpha\,Z_{\alpha e}[\psi;X].
  \label{eq:replica-pure}
\end{equation}
The finite-size factor $F_n$ is common to all the weights, so $w_\tau/w_e=W_{\tau\tau}/W_{ee}=|B|^{1-n}$:
$F_n$ remains in the replica moments but not in the effective area.

\section{Derivations for sections~\ref{sec:coarse} and~\ref{sec:norm}}
\label{app:derivations}\label{app:proof-thm2}

\subsection{The choice of postselection}
\label{app:choice}

The code postselects each interior partner together with the radiation output on a maximally
entangled state. This appendix shows that coarse-graining singles out this choice, as stated at
the end of section~\ref{sec:invariance}. Each of two requirements on the coarse-grained code,
imposed for every shell state, does so: unit mean norm, and the transfer of $S_n(\rhoUV)$ to the
effective area, which fixes the postselection up to normalization.

\paragraph{General postselection.} Every nonzero bra of $\RtUV\rUV$ has the form
$\bra{\MAX}(O\otimes\one)$ for an operator $O$ on $\Hil_{\RtUV}$, and
$\bra{\MAX}(O\otimes\one)=\bra{\MAX}(\one\otimes O^{\mathsf T})$. Postselecting the shell on it is
therefore the same as inserting the unnormalized shell state $(O^{\mathsf T}\otimes\one)\ket\chi$,
whose reduced state on $\rUV$ is $\rho^O=O^{\mathsf T}\rhoUV(O^{\mathsf T})^\dagger$. The Gram
identity~\eqref{eq:gram} and the dressing~\eqref{eq:dressing} do not use the normalization of the
shell vector, so they hold with $\rho^O$ in place of $\rhoUV$. With
$\sum_in_i=n$, and $\hat\rho^O\equiv\rho^O/\tr\rho^O$ for $\tr\rho^O>0$,
\begin{equation}
  W^{\chi,O}_{\alpha\beta}=W_{\alpha\beta}\prod_{i=1}^{C(\alpha)}\tr(\rho^O)^{n_i}
  =\bigl(\tr\rho^O\bigr)^n\,W_{\alpha\beta}\prod_{i=1}^{C(\alpha)}\tr(\hat\rho^O)^{n_i}.
  \label{eq:dressing-A}
\end{equation}

\paragraph{Mean norm.} For an input state $\rho$ of $\ell\rIR$, the encoded state
$V_\chi\rho V_\chi^\dagger$ has mean norm $\tr[M^\chi_1\rho]$, with $M^\chi_1=\E\,V_\chi^\dagger
V_\chi$ the moment operator at $n=1$; in this appendix, $V_\chi$ and $M^\chi_1$ are those of the
general postselection. Its only permutation is $e$, and $W_{ee}=1$
by~\eqref{eq:first-moment}, so~\eqref{eq:dressing-A} gives $M^\chi_1=\tr\rho^O\,\one_{\ell\rIR}$:
the encoded state of every input has mean norm
$\tr\rho^O=\tr[(O^{\mathsf T})^\dagger O^{\mathsf T}\rhoUV]$. This is one for every shell state if
and only if $(O^{\mathsf T})^\dagger O^{\mathsf T}=\one$, that is, if and only if $O$ is unitary.

\paragraph{Effective area.} If $\tr\rho^O=0$, $O^{\mathsf T}$ annihilates the support of $\rhoUV$
and the coarse-grained code vanishes; otherwise,~\eqref{eq:dressing-A} multiplies the ratio
$W_{\tau\tau}/W_{ee}$ of~\eqref{eq:An} by $\tr(\hat\rho^O)^n=e^{-(n-1)S_n(\hat\rho^O)}$,
as~\eqref{eq:transfer} does with $\rhoUV$; the common factor $(\tr\rho^O)^n$ cancels. The effective
area is therefore $\mathcal A_n+S_n(\hat\rho^O)$, and the transfer of $S_n(\rhoUV)$ requires
$S_n(\hat\rho^O)=S_n(\rhoUV)$ for every shell. This holds if $O$ is a multiple of a unitary $O_0$,
since $\hat\rho^O=O_0^{\mathsf T}\rhoUV(O_0^{\mathsf T})^\dagger$ then has the spectrum of $\rhoUV$.
Conversely, for the flat shell, $\rhoUV=\one/|\rUV|$, $\hat\rho^O$ is
$O^{\mathsf T}(O^{\mathsf T})^\dagger$ divided by its trace, and $S_n(\hat\rho^O)=\log|\rUV|$ holds
only if $\hat\rho^O$ is maximally mixed, the only state of $\rUV$ with this R\'enyi entropy. Hence
$O^{\mathsf T}(O^{\mathsf T})^\dagger\propto\one$: $O$ is a multiple of a unitary, and the
postselection is maximally entangled up to normalization.

\subsection{The dynamical model}
\label{app:dynmodel}

\paragraph{Sum over chains.}
The effective area~\eqref{eq:A-spectral} is set by $\Phi^\chi(\alpha)=\E\prod_i\tr Q_\chi^{n_i}$, with
$n_i$ the cycle lengths of $\alpha$ and
\begin{equation*}
  Q_\chi=\tilde U_{J-K+1}^\dagger\cdots\tilde U_J^\dagger\bigl(\one_{B_J}\otimes G_\chi^\dagger G_\chi\bigr)
  \tilde U_J\cdots\tilde U_{J-K+1},
\end{equation*}
where $\tilde U_m=U_m(\one_{B_{m-1}}\otimes\ket{\xi_m}_{\ell_m})$ and $G_\chi=\bigotimes_mG_{\chi_m}$ are as
in~\eqref{eq:closure-dyn}. The rest of this appendix evaluates $\Phi^\chi$, exactly at $n=2$
and at leading order for any $n$. Averaging each shell unitary $U_m$ independently
with~\eqref{eq:weingarten}, for $n\le D_m$, pairs the copies of its outputs $B_m\Rt_m$ by a
permutation $\alpha_m\in\Sym_n$ and those of its inputs $B_{m-1}\ell_m$ by $\beta_m\in\Sym_n$, with
weight $\Wg(\alpha_m\beta_m^{-1},D_m)$. Each
system then gives a factor fixed by the permutations at its ends: $B_{m-1}$ gives
$|B_{m-1}|^{C(\alpha_{m-1}\beta_m^{-1})}$; $\ell_m$, in a pure state, gives one; $\Rt_m$ gives the
trace of a power of $G_{\chi_m}^\dagger G_{\chi_m}$, which has the spectrum of $|r_m|\rho_m$, for each
cycle of $\alpha_m$, that is $|r_m|^n\,p_{\alpha_m}(\rho_m)$ by~\eqref{eq:shell-factor}; and $B_J$
gives $|B_J|^{C(\alpha_J)}$. Summing over the chain
$\vec\alpha\equiv(\alpha_{J-K},\alpha_{J-K+1},\ldots,\alpha_J)$ of output permutations, whose first
entry $\alpha_{J-K}=\alpha$ is the permutation of $B_{J-K}$, and over the $\beta_m$,
\begin{equation}
  \begin{split}
  \Phi^\chi(\alpha)&=\sum_{\alpha_{J-K+1},\ldots,\alpha_J}\,\sum_{\{\beta_m\}}|B_J|^{C(\alpha_J)}\\
  &\quad\times\prod_{m=J-K+1}^{J}\Bigl[|B_{m-1}|^{C(\alpha_{m-1}\beta_m^{-1})}\,
  \Wg\bigl(\alpha_m\beta_m^{-1},D_m\bigr)\,|r_m|^n\,p_{\alpha_m}(\rho_m)\Bigr],
  \end{split}
  \label{eq:boundary-vector}
\end{equation}
in which each step of the chain, from $\alpha_{m-1}$ to $\alpha_m$, is weighted by the sum over
$\beta_m$. Without infall at step $m$, $|\ell_m|=1$,
$U_m$ acts on $B_{m-1}$ alone and $D_m=|B_{m-1}|$, so the factor
$|B_{m-1}|^{C(\alpha_{m-1}\beta_m^{-1})}$ is the matrix element $\Gamma_{\alpha_{m-1}\beta_m}$ of
appendix~\ref{app:perm} at dimension $D_m$, whose inverse is $\Wg(\cdot,D_m)$. The sum over $\beta_m$
then gives $\delta_{\alpha_{m-1}\alpha_m}$, as it must, since $U_m^{\otimes n}$ commutes with the
permutations of the replicas: the chain does not change at that step, which only contributes its
shell factor. If no step of the shell has infall, the chain therefore keeps its first entry
$\alpha$ at every step, so only the constant chain $\vec\alpha=(\alpha,\ldots,\alpha)$ contributes and
$\Phi^\chi(\alpha)=|B_J|^{C(\alpha)}|\rUV|^n\,p_\alpha(\rhoUV)$,
and~\eqref{eq:A-spectral} gives $\mathcal A^\chi_n=\log|B_J|+S_n(\rhoUV)$, as stated in
section~\ref{sec:dynmodel}.

\paragraph{Two emissions.} For two emissions, $J-K=1$, the effective area~\eqref{eq:An} of $V_\chi$
is~\eqref{eq:A-spectral}, with
$Q_\chi=\tilde U_2^\dagger(\one_{B_2}\otimes G_\chi^\dagger G_\chi)\tilde U_2$, which involves only
$U_2$ and the shell. At $n=2$, the two-copy Haar average over $U_2$
gives~\eqref{eq:area-two-step}, and its expansion for large $|B_1|$ and $|B_2|$
gives~\eqref{eq:two-terms-seq}. The full moment is
$\E\tr\rho_X^n=|r_1|^n\sum_{\alpha,\beta}\Phi^\chi(\alpha)\Wg(\alpha\beta^{-1},D_1)Z_{\alpha\beta}[\phi;X]$,
and at $n=2$ the bound of appendix~\ref{app:offdiag}, with $1/|B|$ replaced by
$\Phi^\chi(\tau)/\Phi^\chi(e)$, makes its two negative terms at most $1/|f_1|$ times the positive
ones. For $n\ge3$, the full moment also contains terms in which $\alpha$ or $\beta$ is neither $e$ nor $\tau$.
We do not bound these terms, so~\eqref{eq:islands-two} is an estimate. The effective
area~\eqref{eq:A-spectral} does not involve them, since it depends only on $\Phi^\chi(\tau)$ and
$\Phi^\chi(e)$. At $n=3$, the average over $U_2$ gives
\[
  e^{-2\mathcal A^\chi_3}\simeq\Bigl(1-\frac{1}{|\ell_2|}\Bigr)\Bigl(1-\frac{2}{|\ell_2|}\Bigr)\frac{1}{|B_1|^2}
  +3\Bigl(1-\frac{1}{|\ell_2|}\Bigr)\frac{\tr\rhoUV^2}{|B_1||B_2|}+\frac{\tr\rhoUV^3}{|B_2|^2}.
\]
The first and last terms are the two cuts. The middle term comes from the chains $\vec\alpha=(\alpha_1,\alpha_2)$ in which the permutation
$\alpha_2$ of the shell block is a transposition; for $|\ell_2|\gg1$, it is
$3e^{-[S_2(\rhoUV)-S_3(\rhoUV)]}\le3$ times the geometric mean of the two cuts, so it never changes
the leading exponent, and near a crossing it is of the same order as the two cuts only if
$S_2(\rhoUV)-S_3(\rhoUV)$ is of order one.

\paragraph{\boldmath Exact evaluation at $n=2$.} This paragraph derives~\eqref{eq:area-two-step} from the
sum over chains. At $n=2$, every $\alpha_m$ and $\beta_m$ is $e$ or $\tau$, and the
sum over $\beta_m$ in~\eqref{eq:boundary-vector} can be done at each step. For $D_m>1$, which
excludes only trivial steps, $\Wg(e,D_m)=1/(D_m^2-1)$ and $\Wg(\tau,D_m)=-1/(D_m(D_m^2-1))$, so
\begin{equation*}
  \sum_{\beta_m}|B_{m-1}|^{C(\alpha_{m-1}\beta_m^{-1})}\,\Wg\bigl(\alpha_m\beta_m^{-1},D_m\bigr)
  =\frac{|B_{m-1}|}{D_m(D_m^2-1)}\times
  \begin{cases}
    |B_{m-1}|D_m-1, & \alpha_m=\alpha_{m-1},\\
    D_m-|B_{m-1}|, & \alpha_m\neq\alpha_{m-1}.
  \end{cases}
\end{equation*}
The first line is the weight for keeping the permutation at a step, and the second the weight for
changing it, which vanishes without infall. The shell factor
$|r_m|^n\,p_{\alpha_m}(\rho_m)$ of~\eqref{eq:boundary-vector} is $|r_m|^2$ for $\alpha_m=e$
and $|r_m|^2\tr\rho_m^2$ for $\alpha_m=\tau$; the last black hole gives
$|B_J|^2$ or $|B_J|$. For one block, $J=2$,
only $\alpha_2$ is summed: the chains $\vec\alpha=(\alpha_1,\alpha_2)$ of $\Phi^\chi(e)$ are $(e,e)$ and $(e,\tau)$,
and those of $\Phi^\chi(\tau)$ are $(\tau,e)$ and $(\tau,\tau)$, so that, up to the same positive factor,
\begin{equation*}
  \begin{gathered}
  \Phi^\chi(e)\propto(|B_1|D_2-1)\,|B_2|^2+(D_2-|B_1|)\,\muUV|B_2|,\\
  \Phi^\chi(\tau)\propto(D_2-|B_1|)\,|B_2|^2+(|B_1|D_2-1)\,\muUV|B_2|.
  \end{gathered}
\end{equation*}
Dividing the second line by the first gives~\eqref{eq:area-two-step}.

\paragraph{Competing cuts at leading order.} The purpose of this paragraph is to
prove~\eqref{eq:two-cuts}: for any fixed integer $n\ge2$, the effective area is, at leading order, the
smallest of the areas $c_m\equiv c_m(n)$ of~\eqref{eq:cut-m}.
The proof also shows which chain corresponds to the cut at each $B_m$. We
fix $n$ and $K$ and take $|\ell_m|\gg1$, that is $D_m\gg|B_{m-1}|$, in the shell steps.

\emph{Which $\beta_m$ survives.} In the sum over $\beta_m$ in~\eqref{eq:boundary-vector}, only the term
$\beta_m=\alpha_m$ survives. To see this, compare it with a term in which $\beta_m$ differs from
$\alpha_m$ by $d\equiv|\alpha_m\beta_m^{-1}|\ge1$ transpositions. Two factors depend on $\beta_m$.
\begin{itemize}
\item \emph{Gain.} The factor $|B_{m-1}|^{C(\alpha_{m-1}\beta_m^{-1})}$ grows by at most $|B_{m-1}|^d$. The
reason is that $\alpha_{m-1}\beta_m^{-1}=(\alpha_{m-1}\alpha_m^{-1})(\alpha_m\beta_m^{-1})$, where the last
bracket is a product of $d$ transpositions. Multiplying by one transposition changes the number of
cycles by exactly one, so
$C(\alpha_{m-1}\beta_m^{-1})\le C(\alpha_{m-1}\alpha_m^{-1})+d$ for any $\alpha_{m-1}$.
\item \emph{Loss.} By~\eqref{eq:wg-large}, the Weingarten function $\Wg(\alpha_m\beta_m^{-1},D_m)$ is smaller than
$\Wg(e,D_m)$ by a factor of order $D_m^{-d}$.
\item \emph{Net.} Since $D_m=|B_{m-1}||\ell_m|$, the term is suppressed by at least a factor of order
$|B_{m-1}|^d/D_m^d=|\ell_m|^{-d}$, which is small for $|\ell_m|\gg1$.
\end{itemize}

\emph{Weight of a chain.} We now set $\beta_m=\alpha_m$ in~\eqref{eq:boundary-vector} and simplify in
three steps.
\begin{enumerate}
\item \emph{Rewrite the black-hole factors.} Since $C(\pi)=n-|\pi|$ for every permutation $\pi$,
\begin{equation*}
  |B_{m-1}|^{C(\alpha_{m-1}\alpha_m^{-1})}=|B_{m-1}|^n\,|B_{m-1}|^{-|\alpha_{m-1}\alpha_m^{-1}|},\qquad
  |B_J|^{C(\alpha_J)}=|B_J|^n\,|B_J|^{-|\alpha_J|}.
\end{equation*}
\item \emph{Collect the factors that do not depend on the chain.} At leading order, $\Wg(e,D_m)=D_m^{-n}$,
and $D_m=|B_m||r_m|$, so the contribution of step $m$ is $(|B_{m-1}||r_m|/D_m)^n$, which equals $(|B_{m-1}|/|B_m|)^n$. In the product
over the steps, the intermediate black holes cancel, which leaves $(|B_{J-K}|/|B_J|)^n$. Multiplying by
the factor $|B_J|^n$ from item 1 gives $|B_{J-K}|^n$. This factor is common to
all chains.
\item \emph{Collect the rest.} What remains is $|B_{m-1}|^{-|\alpha_{m-1}\alpha_m^{-1}|}$ and
$p_{\alpha_m}(\rho_m)$ for each step $m$, and $|B_J|^{-|\alpha_J|}$. We rename $m-1$ as $m$ in the
first of these and define $\alpha_{J+1}\equiv e$, so that $|B_J|^{-|\alpha_J|}$ is the term $m=J$ of the
same product.
\end{enumerate}
The result is
\begin{equation}
  \begin{gathered}
  \Phi^\chi(\alpha)\simeq|B_{J-K}|^n\sum_{\vec\alpha:\,\alpha_{J-K}=\alpha}\mathcal W_{\vec\alpha},\\
  \mathcal W_{\vec\alpha}=\prod_{m=J-K}^{J}|B_m|^{-|\alpha_m\alpha_{m+1}^{-1}|}\prod_{j=J-K+1}^{J}p_{\alpha_j}(\rho_j).
  \end{gathered}
  \label{eq:chain-weight}
\end{equation}
The weight $\mathcal W_{\vec\alpha}$ thus contains a negative power of $|B_m|$ wherever the permutation changes,
and a factor $p_{\alpha_j}(\rho_j)\le1$ for each shell block on which $\alpha_j\ne e$. The common factor $|B_{J-K}|^n$ cancels in the ratio
$\Phi^\chi(\tau)/\Phi^\chi(e)$ that sets the effective area, so only the weights $\mathcal W_{\vec\alpha}$
matter.

\emph{Chains of $\Phi^\chi(e)$.} Every weight is at most $1$, and the constant chain $(e,\ldots,e)$ has
weight $1$. There are $(n!)^K$ chains, so the sum of the weights lies between $1$ and $(n!)^K$.

\emph{Chains of $\Phi^\chi(\tau)$ with one change.} Every chain of $\Phi^\chi(\tau)$ starts at
$\alpha_{J-K}=\tau$ and ends at $\alpha_{J+1}=e$, so its permutation must change somewhere. Suppose first
that it changes only once, at $B_m$: $\alpha_j=\tau$ for $j\le m$ and $\alpha_j=e$ for $j>m$. Then only two
kinds of factors in~\eqref{eq:chain-weight} differ from $1$:
\begin{itemize}
\item the change at $B_m$ gives $|B_m|^{-|\tau|}=|B_m|^{-(n-1)}$;
\item each shell block $j\le m$ has $\alpha_j=\tau$ and gives
$p_\tau(\rho_j)=e^{-(n-1)S_n(\rho_j)}$.
\end{itemize}
Their product is
\begin{equation*}
  \mathcal W_{\vec\alpha}=|B_m|^{-(n-1)}\prod_{j=J-K+1}^{m}e^{-(n-1)S_n(\rho_j)}
  =e^{-(n-1)\left[\log|B_m|+\sum_{j=J-K+1}^{m}S_n(\rho_j)\right]}=e^{-(n-1)c_m}.
\end{equation*}
The place where the permutation changes is therefore the cut: there is one such chain for each $B_m$,
and its weight is set by the area $c_m$. The largest of these weights belongs to the smallest area and is
$e^{-(n-1)\min_mc_m}$.

\emph{Chains of $\Phi^\chi(\tau)$ with several changes.} The other chains go from $\tau$ to $e$ through
other permutations, at different black holes. We show that their weights are no larger than the largest
weight found above:
\begin{equation*}
  \mathcal W_{\vec\alpha}\le e^{-(n-1)\min_mc_m}\qquad\text{for every chain of }\Phi^\chi(\tau).
\end{equation*}
A simple example is $n=3$ with two emissions, $J=2$ and $K=1$, where the two areas are $c_1=\log|B_1|$ and
$c_2=\log|B_2|+S_3(\rho_2)$. In the chain $\tau\to(12)\to e$, the permutation changes by one transposition
at $B_1$ and by one at $B_2$. The shell block has $\alpha_2=(12)$, which joins two of the three copies of
$\rho_2$, so it gives $\tr\rho_2^2\,\tr\rho_2=e^{-S_2(\rho_2)}$. By~\eqref{eq:chain-weight},
\begin{equation*}
  \begin{aligned}
  -\log\mathcal W_{\vec\alpha}&=\log|B_1|+\log|B_2|+S_2(\rho_2)\\
  &\ge\log|B_1|+\bigl[\log|B_2|+S_3(\rho_2)\bigr]=c_1+c_2\ge2\min(c_1,c_2),
  \end{aligned}
\end{equation*}
since $S_2\ge S_3$. Of the two chains with one change, the one with the larger weight has
$-\log\mathcal W_{\vec\alpha}=2\min(c_1,c_2)$, so the weight of the chain through $(12)$ is no larger.

In this example, one transposition is removed at $B_1$ and gives $c_1$, and one is removed at $B_2$ and
gives $c_2$. In general, $\tau$ is a product of $n-1$ transpositions, and all of them must be removed
before the chain ends at $e$. If $d_m$ of them are removed at $B_m$, then $\sum_md_m=n-1$, and we show that
\begin{equation*}
  -\log\mathcal W_{\vec\alpha}\ge\sum_{m=J-K}^{J}d_m\,c_m\ge(n-1)\min_mc_m .
\end{equation*}
The first inequality takes three steps.
\begin{enumerate}
\item \emph{Shell factors.} R\'enyi entropies do not increase with the index, so for $1\le k\le n$
\begin{equation*}
  \tr\rho_j^k=e^{-(k-1)S_k(\rho_j)}\le e^{-(k-1)S_n(\rho_j)} .
\end{equation*}
We multiply this over the cycles of $\alpha_j$, with $k$ the length of each cycle. The numbers $k-1$ add
up to $|\alpha_j|$, so $p_{\alpha_j}(\rho_j)\le e^{-|\alpha_j|S_n(\rho_j)}$,
and~\eqref{eq:chain-weight} gives
\begin{equation*}
  -\log\mathcal W_{\vec\alpha}\ge\sum_{m=J-K}^{J}|\alpha_m\alpha_{m+1}^{-1}|\log|B_m|
  +\sum_{j=J-K+1}^{J}|\alpha_j|\,S_n(\rho_j).
\end{equation*}
\item \emph{Counting transpositions.} The number of transpositions left at step $m$ is $|\alpha_m|$. It
is $n-1$ at the start and $0$ at the end. Let $a_m\equiv\min_{J-K\le i\le m}|\alpha_i|$ be its smallest value up
to step $m$, and let $d_m\equiv a_m-a_{m+1}\ge0$ be the number removed at $B_m$. If $|\alpha_m|$ never
increases along the chain, then simply $a_m=|\alpha_m|$; the minimum is needed only for chains in which it
does. The $d_m$ add up to $n-1$, and two bounds hold:
\begin{itemize}
\item $|\alpha_m\alpha_{m+1}^{-1}|\ge d_m$. This is trivial if $d_m=0$. If $d_m>0$, the smallest value drops
at step $m+1$, so $a_{m+1}=|\alpha_{m+1}|$. Since $a_m\le|\alpha_m|$, the triangle inequality gives
$d_m\le|\alpha_m|-|\alpha_{m+1}|\le|\alpha_m\alpha_{m+1}^{-1}|$.
\item $|\alpha_j|\ge\sum_{m\ge j}d_m$. The sum is $a_j-a_{J+1}=a_j$, since $a_{J+1}=0$, and $a_j\le|\alpha_j|$ by
definition.
\end{itemize}
\item \emph{Collecting the terms.} We insert the two bounds into step 1. The number $d_m$ then multiplies
$\log|B_m|$, and it multiplies $S_n(\rho_j)$ for every $j\le m$:
\begin{equation*}
  -\log\mathcal W_{\vec\alpha}\ge\sum_{m=J-K}^{J}d_m\Bigl[\log|B_m|+\sum_{j=J-K+1}^{m}S_n(\rho_j)\Bigr]
  =\sum_{m=J-K}^{J}d_m\,c_m .
\end{equation*}
For $m=J-K$, the sum over $j$ is empty, because $B_{J-K}$ comes before the shell, and
$c_{J-K}=\log|B_{J-K}|$.
\end{enumerate}

\emph{Result.} We now add up the weights. All of them are positive, and each sum has $(n!)^K$ chains. A sum
is therefore at least its largest weight and at most $(n!)^K$ times its largest weight:
\begin{equation*}
  \begin{aligned}
  \text{for }\Phi^\chi(e):&\qquad 1\le\sum_{\vec\alpha}\mathcal W_{\vec\alpha}\le(n!)^K,\\
  \text{for }\Phi^\chi(\tau):&\qquad e^{-(n-1)\min_mc_m}\le\sum_{\vec\alpha}\mathcal W_{\vec\alpha}
  \le(n!)^K\,e^{-(n-1)\min_mc_m}.
  \end{aligned}
\end{equation*}
By~\eqref{eq:A-spectral}, $\mathcal A^\chi_n=\frac{1}{n-1}\log[\Phi^\chi(e)/\Phi^\chi(\tau)]$, so
the difference between $\mathcal A^\chi_n$ and $\min_mc_m$ is at most $\frac{K}{n-1}\log(n!)$, up to
corrections of order $1/|\ell_m|$ from the terms with $\beta_m\ne\alpha_m$ that were dropped
in~\eqref{eq:chain-weight}. At fixed $n$ and $K$, the bound is a constant and these corrections are small, while the areas
are large. At leading order, $\mathcal A^\chi_n=\min_mc_m$, which
is~\eqref{eq:two-cuts}.

\emph{Limitations.} When the two smallest areas are nearly equal, several chains have comparable weights.
The leading order is still $\min_mc_m$, but the correction to it then depends on all of these chains.
The argument holds for integer $n\ge2$ and does not determine the continuation to $n=1$.

\subsection{Norm fluctuations}
\label{app:proofs}

\paragraph{Moments of the norm.} Since $\E(N^\chi_\rho)^n=\tr[M^\chi_n\rho^{\otimes n}]$, the
dressing~\eqref{eq:dressing} gives $\E(N^\chi_\rho)^n=\sum_{\alpha,\beta}W^\chi_{\alpha\beta}
\tr\bigl[(T^{(\ell)}_\beta\otimes T^{(\rIR)}_\alpha)\rho^{\otimes n}\bigr]$. For a
pure infalling state, $\rho=\ket\xi\!\bra\xi\otimes\rhoIR$, the factor
$\tr[T^{(\ell)}_\beta(\ket\xi\!\bra\xi)^{\otimes n}]=1$, and the sum over $\beta$
with~\eqref{eq:perm-trace} and~\eqref{eq:walpha} gives
\begin{equation}
  \E\bigl(N^\chi_\rho\bigr)^n=\sum_{\alpha\in\Sym_n}w_\alpha\prod_{i=1}^{C(\alpha)}\bigl[\tr\rhoIR^{n_i}\,\tr\rhoUV^{n_i}\bigr].
  \label{eq:norm-moments}
\end{equation}
At $n=1$, $w_e=1$, so the mean norm is one. At $n=2$, the four terms of the double sum are $W_{ee}$,
$W_{(12)(12)}e^{-S_2(\rho)-S_2(\rhoUV)}$, $W_{e(12)}e^{-S_2(\rho_\ell)}$ and
$W_{(12)e}e^{-S_2(\rhoIR)-S_2(\rhoUV)}$, since a transposition on both systems gives $\tr\rho^2$
and on one of them the purity of its reduced state, $\rho_\ell$ or $\rhoIR$; with~\eqref{eq:W2} and $W_{ee}-1=1/(\DU^2-1)$,
the variance for a general input is
\begin{equation}
  \Var N^\chi_\rho=\frac{1}{\DU^2-1}\Bigl[1+\frac{\DU^2}{|B|}e^{-S_2(\rho)-S_2(\rhoUV)}
  -\DU\,e^{-S_2(\rho_\ell)}-\frac{\DU}{|B|}e^{-S_2(\rhoIR)-S_2(\rhoUV)}\Bigr],
  \label{eq:norm-var}
\end{equation}
the analogue in the global Haar model of the variance of the static code of~\cite{Akers:2022qdl}, evaluated
on $\rho\otimes\rhoUV$. For a product input, $\rho=\rho_\ell\otimes\rhoIR$, with $|B|=\DU/|r|$, the
bracket factorizes,
\begin{equation}
  \Var N^\chi_\rho=\frac{(\DU\mu_\ell-1)(|r|\muIR\muUV-1)}{\DU^2-1},\qquad
  \mu_Z\equiv\tr\rho_Z^2.
  \label{eq:var-product}
\end{equation}
When the IR pairs are maximally entangled, $\muIR=1/|\rIR|$, and this is~\eqref{eq:var-hawking}.
For a pure infalling state, $S_2(\rho)=S_2(\rhoIR)$ and $S_2(\rho_\ell)=0$, and~\eqref{eq:norm-var}
becomes $(\DU e^{-x}/|B|-1)/(\DU+1)$ with $x=S_2(\rhoIR)+S_2(\rhoUV)$, which
is~\eqref{eq:var-Sgen2} since $e^{-\mathcal A^\chi_2}=e^{-S_2(\rhoUV)}/|B|$. It vanishes if and only
if $e^{x}=\DU/|B|=|\rIR||\rUV|$, and since $e^{S_2(\rhoIR)}\le|\rIR|$ and $e^{S_2(\rhoUV)}\le|\rUV|$,
with equality only for maximally mixed states, this requires both states to be maximally mixed.

\paragraph{Emission history.} This paragraph derives the variance~\eqref{eq:var-emission} in three steps.

\emph{The norm as an overlap.} In both models, the straightening~\eqref{eq:straighten} gives
\[
  \ket\Psi_{LB\RUV\RIR}=\bigl(G_\chi\otimes\one_{LB\RIR}\bigr)\ket{\Psi_0}_{LB\RtUV\RIR},
\]
with $G_\chi$ mapping $\RtUV$ to $\RUV$, and $B=B_J$ in the dynamical model. Here $\ket{\Psi_0}$ is the fundamental state with the
shell replaced by maximally entangled pairs, whose exterior partners are identified with $\RtUV$. For maximally entangled IR pairs, where
$\rho=\rho_\ell\otimes\one_{\rIR}/|\rIR|$, this state
is normalized in every realization by~\eqref{eq:hawking}, and~\eqref{eq:closure} gives
\begin{equation}
  N^\chi_\rho=\bra{\Psi_0}G_\chi^\dagger G_\chi\ket{\Psi_0}=d\,\tr\bigl[\rhoUV\,\rho_0\bigr],\qquad d\equiv|\rUV|,
  \label{eq:N-sigma}
\end{equation}
with $\rho_0$ the reduced state of $\ket{\Psi_0}$ on $\RtUV$. The norm is the overlap of the shell state $\rhoUV$ with the
state $\rho_0$ of the radiation emitted with it. For $d=1$, it is one, so we take $d>1$.

\emph{The average over the code.} The shell state $\rhoUV$ is fixed, and only $\rho_0$ depends on the random unitaries. The
average therefore acts on $\rho_0$ only:
\begin{equation*}
  \E N^\chi_\rho=d\,\tr\bigl[\rhoUV\,\E\,\rho_0\bigr],\qquad
  \E\bigl(N^\chi_\rho\bigr)^2=d^2\,\E\bigl(\tr[\rhoUV\,\rho_0]\bigr)^2
  =d^2\,\tr\bigl[\rhoUV^{\otimes2}\,\E\,\rho_0^{\otimes2}\bigr].
\end{equation*}
Since $\RtUV$ is an output of a Haar-random unitary, the
invariance of the Haar measure implies that $\rho_0$ and $\mathcal U\rho_0\,\mathcal U^\dagger$ have the same distribution for
every unitary $\mathcal U$ on $\RtUV$. Hence $\E\,\rho_0$ commutes with every $\mathcal U$, and $\E\,\rho_0^{\otimes2}$ commutes with every
$\mathcal U\otimes\mathcal U$. On two copies of $\RtUV$, the only such operators are combinations of the identity and the
swap, so
\begin{equation*}
  \E\,\rho_0=\frac{\one_{\RtUV}}{d},\qquad \E\,\rho_0^{\otimes2}=a\,\one_{\RtUV}^{\otimes2}+b\,T^{(\RtUV)}_{(12)},
\end{equation*}
with two numbers $a$ and $b$. The first equation gives $\E N^\chi_\rho=1$. For the second, we use~\eqref{eq:perm-trace}: the identity and the swap have
the traces $d^2$ and $d$, and their traces with $\rhoUV^{\otimes2}$ are $1$ and $\tr\rhoUV^2=\muUV$. Since $\tr\rho_0=1$, we find
\begin{equation*}
  \begin{aligned}
  1=(\tr\rho_0)^2=\tr\E\,\rho_0^{\otimes2}&=ad^2+bd,\\
  \E\bigl(N^\chi_\rho\bigr)^2=d^2\,\tr\bigl[\rhoUV^{\otimes2}\,\E\,\rho_0^{\otimes2}\bigr]&=ad^2+bd^2\muUV.
  \end{aligned}
\end{equation*}
Since the mean norm is one, the variance is the second line minus the first,
\begin{equation}
  \Var N^\chi_\rho=bd\,(d\muUV-1).
  \label{eq:var-history}
\end{equation}

\emph{The coefficient $b$.} The trace of $\rho_0$ gives one condition on $a$ and $b$, and we need a second. The trace of
$\E\,\rho_0^{\otimes2}$ with the swap would give it. By~\eqref{eq:perm-trace}, this trace is the mean purity of $\rho_0$. We do not
know it in advance, because $\rho_0$ is the state of only a part of the output of the unitary that emitted the shell. We do know the
purity of the full output: a unitary preserves the purity, so it equals that of the input. We therefore first find the coefficients
for the state $\rho_{\mathrm{out}}$ of the full output, and then trace out the rest of the output.

Let this unitary act on a space of dimension $D$. In the global Haar model, its input is fixed. In the dynamical model, the input
is prepared by the earlier unitaries, which are independent of this one. In both models, multiplying the unitary by some
$\mathcal U$ therefore leaves the input unchanged and turns $\rho_{\mathrm{out}}$ into
$\mathcal U\rho_{\mathrm{out}}\,\mathcal U^\dagger$. By the same argument as for $\rho_0$, we have
$\E\,\rho_{\mathrm{out}}^{\otimes2}=a'\one_{\mathrm{out}}^{\otimes2}+b'T^{(\mathrm{out})}_{(12)}$. The two operators have the traces
$D^2$ and~$D$, and the square of the swap is the identity. The mean purity of $\rho_{\mathrm{out}}$ is that of the input,
$\bar\mu_{\mathrm{in}}$, so the two conditions are
\begin{equation*}
  \begin{aligned}
  1=\tr\E\,\rho_{\mathrm{out}}^{\otimes2}&=a'D^2+b'D,\\
  \bar\mu_{\mathrm{in}}=\tr\bigl[T^{(\mathrm{out})}_{(12)}\,\E\,\rho_{\mathrm{out}}^{\otimes2}\bigr]&=a'D+b'D^2,
  \end{aligned}
  \qquad\text{so}\qquad b'D=\frac{D\bar\mu_{\mathrm{in}}-1}{D^2-1}.
\end{equation*}
We now trace out the rest of the output, of dimension $D/d$, to return from $\rho_{\mathrm{out}}$ to $\rho_0$. The identity
and the swap are products of the same operators on $\RtUV$ and on the rest, where their traces are $(D/d)^2$ and
$D/d$. The partial trace therefore turns $\one_{\mathrm{out}}^{\otimes2}$ into $(D/d)^2\,\one_{\RtUV}^{\otimes2}$ and $T^{(\mathrm{out})}_{(12)}$ into
$(D/d)\,T^{(\RtUV)}_{(12)}$. Hence $b=b'D/d$, that is,
$bd=b'D$, and~\eqref{eq:var-history} becomes~\eqref{eq:var-emission}.

\section{Relation to the static code}
\label{app:static}

This appendix compares the code~\eqref{eq:V} with the static code of~\cite{Akers:2022qdl}. In the global Haar model,
integrating out a flat shell gives a code of the same kind, as section~\ref{sec:coarse-def} showed. This does not hold for the
static code, because the interior partners enter its unitary.

\paragraph{The static code.} Its unitary takes the interior partners $r$ as a third input:
\begin{equation}
  V_{\mathrm s}=\sqrt{|P|}\,\bigl(\bra0_P\otimes\one_B\bigr)\,U_{\mathrm s}\,\bigl(\one_{\ell r}\otimes\ket0_f\bigr),\qquad
  D\equiv|\ell||r||f|=|B||P|,
  \label{eq:Vs}
\end{equation}
where $U_{\mathrm s}$ is Haar random on $U(D)$, and the output $P$ is projected on a fixed state. We take all
dimensions as in~\eqref{eq:V}, so that $D=|r|\DU$ and $|P|=|r|^2$.

\paragraph{Second moment.} The comparison uses the second moment operator
$M_2=\E[(V_{\mathrm s}^\dagger V_{\mathrm s})^{\otimes2}]$, which determines the variance of the norm. By~\eqref{eq:Vs},
$V_{\mathrm s}^\dagger V_{\mathrm s}=|P|\bra0_fU_{\mathrm s}^\dagger\Pi\,U_{\mathrm s}\ket0_f$, where
$\Pi\equiv\ket0\!\bra0_P\otimes\one_B$ is a projector of rank $|B|$. As for $\rho_{\mathrm{out}}$ in
appendix~\ref{app:proofs}, the average over $U_{\mathrm s}$ is a combination of the identity and the swap on two
copies. Its traces with these operators give two equations for the coefficients:
\begin{equation*}
  \E\bigl[(U_{\mathrm s}^\dagger\Pi\,U_{\mathrm s})^{\otimes2}\bigr]=x\,\one_{\ell rf}^{\otimes2}+y\,T^{(\ell rf)}_{(12)},\qquad
  \begin{aligned}
  xD^2+yD&=(\tr\Pi)^2=|B|^2,\\
  xD+yD^2&=\tr\Pi^2=|B|.
  \end{aligned}
\end{equation*}
We solve for $x$ and $y$, use $|B|=D/|P|$, and multiply by $|P|^2$. With $f$ in the state $\ket0_f$,
\begin{equation}
  M_2=(1-a)\,\one_{\ell r}^{\otimes2}+a\,D\,T^{(\ell r)}_{(12)},\qquad a\equiv\frac{|P|-1}{D^2-1}.
  \label{eq:M2-static}
\end{equation}
Unlike in~\eqref{eq:Wab}, the same permutation acts on $\ell$ and $r$, because both enter the unitary.

For a normalized input $\rho$, the mean norm is one, and the variance is that found in~\cite{Akers:2022qdl},
\begin{equation*}
  \tr\bigl[M_2\,\rho^{\otimes2}\bigr]-1=a\bigl(D\,\tr\rho^2-1\bigr)=a\bigl(D\,e^{-S_2(\rho)}-1\bigr).
\end{equation*}
For maximally entangled pairs and pure infall, $\rho=\ket\xi\!\bra\xi\otimes\one_r/|r|$, it is
$a(\DU-1)$, which is positive for $|r|>1$. In the global Haar model, it vanishes, since that code is isometric on these
states~\eqref{eq:hawking}.

\paragraph{Coarse-graining.} We now insert a shell into the static code as in~\eqref{eq:Vchi} and ask whether the result is
again a static code. The Gram identity~\eqref{eq:gram} holds for any code and gives
\begin{equation}
  M^\chi_2=\tr_{\rUV^{\otimes2}}\bigl[M_2\,(\one_{\ell\rIR}^{\otimes2}\otimes\rhoUV^{\otimes2})\bigr]
  =(1-a)\,\one_{\ell\rIR}^{\otimes2}+a\,D\,\muUV\,T^{(\ell\rIR)}_{(12)},
  \label{eq:M2chi-static}
\end{equation}
where the swap on two copies of $\rUV$ gives the factor $\muUV=\tr\rhoUV^2$.

A static code with the same input and output, $\ell\rIR$ and $B\RUV$, has a postselected system $P'$ and total dimension
$D'=|B||\RUV||P'|$. By~\eqref{eq:M2-static}, its second moment is
\begin{equation*}
  M_2'=(1-a')\,\one_{\ell\rIR}^{\otimes2}+a'D'\,T^{(\ell\rIR)}_{(12)},\qquad a'\equiv\frac{|P'|-1}{D'^2-1}.
\end{equation*}
For $|\ell||\rIR|\ge2$, the identity and the swap are linearly independent, so this equals~\eqref{eq:M2chi-static}
only if $a'=a$ and $D'=D\muUV$.

For a flat shell with $|\rUV|\ge2$, these two conditions contradict each other. Its purity is
$\muUV=1/|\rUV|$, so the second condition gives $D'=D/|\rUV|$, and hence $|P'|=|P|/|\rUV|^2$. The first condition is then
\begin{equation*}
  \frac{|P|-|\rUV|^2}{D^2-|\rUV|^2}=\frac{|P|-1}{D^2-1},\qquad\text{that is,}\qquad
  \bigl(|\rUV|^2-1\bigr)\bigl(D^2-|P|\bigr)=0,
\end{equation*}
which is impossible, since $|P|\le D<D^2$. The static ensemble is therefore not closed under coarse-graining, even for flat
shells.

The mismatch is small, however. For a flat shell, take the static code with $|P'|=|P|$, so that $D'=|\rUV|D$. Then
$a'D'=aD\,\muUV\,[1+O(D^{-2})]$, and $1-a'$ differs from $1-a$ by less than $|P|/D^2$. The second moments $M_2'$ and $M^\chi_2$
therefore agree up to relative corrections of order $|P|/D^2$.

\paragraph{The reason for the difference.} The two codes differ in where the interior partners $\rUV$ of the shell appear.
In the static code, they are an input of the unitary. Inserting the shell state turns this input into the output $\RUV$, so
the coarse-grained code contains a partial transpose of $U_{\mathrm s}$, which is in general not unitary~\cite{Kim:2022pfp}.
In the code~\eqref{eq:V}, $\rUV$ appears only in the postselection. By~\eqref{eq:straighten},
inserting the shell state then connects $\RUV$ to the output $\RtUV$ of $U$, and $U$ stays the same.

\providecommand{\href}[2]{#2}\begingroup\raggedright\endgroup
\end{document}